\documentclass[aps,prl,reprint,preprintnumbers,superscriptaddress,amsmath,amssymb,floatfix,longbibliography]{revtex4-2}
\usepackage[caption=false]{subfig}
\usepackage{graphicx}
\usepackage{xcolor}
\usepackage{amsmath}
\usepackage{bm}
\usepackage{booktabs}
\usepackage{footnote}
\usepackage[colorlinks,citecolor=blue,urlcolor=blue,linkcolor=red]{hyperref}

\input{wick_appendix/preamble}
\begin{document}
\title{Pseudoscalar Systems below 2.6 GeV from Lattice QCD with $N_f=1$ Strange Quarks}

\author{\small Qingyang Liu}
\email{qyliu@ihep.ac.cn}
\affiliation{Institute of High Energy Physics, Chinese Academy of Sciences, Beijing 100049, People's Republic of China}
\affiliation{School of Physical Sciences, University of Chinese Academy of Sciences, Beijing 100049, People's Republic of China}
\author{Ying Chen}
\email{cheny@ihep.ac.cn}
\affiliation{Institute of High Energy Physics, Chinese Academy of Sciences, Beijing 100049, People's Republic of China}
\affiliation{School of Physical Sciences, University of Chinese Academy of Sciences, Beijing 100049, People's Republic of China}
\author{Long-Cheng Gui }
\email{guilongcheng@hunnu.edu.cn}
\affiliation{Department of Physics, Hunan Normal University, and Key Laboratory of Low-Dimensional Quantum Structures and Quantum Control of Ministry of Education,   Changsha 410081, China}
\affiliation{Synergetic Innovation Center for Quantum Effects and Applications (SICQEA), Hunan Normal University, Changsha 410081, China }
\author{Ming Gong}
\affiliation{Institute of High Energy Physics, Chinese Academy of Sciences, Beijing 100049, People's Republic of China}
\author{\small Wei Sun}
\affiliation{Institute of High Energy Physics, Chinese Academy of Sciences, Beijing 100049, People's Republic of China}



\begin{abstract}
The spectrum of pseudoscalar systems below 2.6 GeV is investigated in lattice QCD with one flavor of dynamical strange quarks. We introduce interpolating operators resembling $s\bar{s}$ mesons, glueballs, and the two- or three-meson systems permitted in the pseudoscalar channel, from which the energy eigenstates and their operator couplings are derived. A state $X$ of a mass about 2.6 GeV couples almost exclusively to the pseudoscalar gluonic operator, but couples little to $s\bar{s}$ and multi-meson operators. In this sense, the state $X$ is dominated by the lowest pseudoscalar glueball and has little $s\bar{s}$ component. If $X(2370)$ observed by BESIII corresponds to the $X$ state, its isolated appearance and its decay properties can be understood. Its much larger production rate than that of the pure pseudoscalar glueball is attributed to the glueball-charmonium mixing. This work serves as a proof-of-concept study and the systematic uncertainties need to be under control by more sophisticated lattice setups.     
\end{abstract}

\maketitle
\paragraph{Introduction---}
Quantum chromodynamics expects that gluons can form bound states via their self-interactions. Lattice QCD calculations in the quenched approximation verify the existence of pure glueballs and predict their spectrum~\cite{Morningstar:1999rf,Chen:2005mg,Gui:2019dtm,Athenodorou:2020ani}, which are also confirmed to some extent by the full QCD lattice studies with dynamical quarks~\cite{Gregory:2012hu,Sun:2017ipk,Chen:2021dvn,Athenodorou:2023ntf}. The masses of the scalar, the tensor and the pseudoscalar glueballs lie in the ranges $1.5-1.7$ GeV, $2.2-2.4$ GeV and $2.3-2.8$ GeV, respectively. However, these full QCD lattice calculations only involve gluonic operators and do not consider the resonance nature of glueballs and their possible mixing with conventional $q\bar{q}$ mesons. A preliminary full QCD study in the scalar channel~\cite{Brett:2019tzr} shows the complication when these properties of glueballs are considered.

Experimental studies have identified several glueball candidates, such as $f_0(1370,1500,1710)$ for the scalar glueball, $\xi(2230)$ and $f_2(2340)$ for the tensor glueball, as well as $X(2370)$ for the pseudoscalar glueball. Especially for $X(2370)$, ever since its first observation by the BESIII Collaboration in 2011~\cite{BESIII:2010gmv} (A pseudoscalar meson, $\eta(2320)$, was observed in $p\bar{p}\to (\eta\eta\eta,\eta\pi\pi)$ around 2000~\cite{Zou:1998nr,Anisovich:2000ix}), its existence was confirmed by follow-up experiments~\cite{BESIII:2016fbr,BESIII:2019wkp} and its quantum numbers are determined to be $J^{PC}=0^{-+}$~\cite{BESIII:2023wfi}. Recently, more decay modes of $X(2370)$ was reported~\cite{Huang:2025pyv,BESIII:2026rzt}, and the non-observation of $K\bar{K}^*$ decay support $X(2370)$ to be a flavor singlet~\cite{BESIII:2026mvn}. Combining experimental observations and theoretical inputs, BESIII now assigns $X(2370)$ to be a meson with a dominant component of the lightest pseudoscalar glueball. However, experiments and theories do not exclude other interpretations completely, such as a radial excitation of $\eta/\eta'$, a hadronic molecule ($\Sigma\bar{\Sigma}$ molecule~\cite{Ben:2026afy} for example), a hybrid meson~\cite{Zhang:2026poz}, or an admixture of the glueball degree of freedom and substantial components of these states. We will explore some of these possibilities from the lattice QCD calculation.  
 
Apart from $X(2370)$, there are quite a few pseudoscalar mesons established in experiments, such as $\eta,\eta',\eta(1405/1475),\eta(1760),X(1835),\eta(2225)$. In addition, multi-hadron states can form pseudoscalar systems with energies starting from $3m_\pi$. It is almost impossible to study the pseudoscalar channel up to the mass region of $X(2370)$ by lattice QCD with multiple flavors of light dynamical quarks in the present era. So we plan to carry out the related study in lattice QCD with $N_f=1$ dynamical strange quarks, which has been successfully applied to the study of glueball-$s\bar{s}$ mixing in the scalar channel~\cite{Gui:2026adh}. This framework possesses a much sparser pseudoscalar spectrum and facilitates identifying the possible energy eigenstates up to 2.6 GeV as many as possible.
 \begin{table*}[t]
    \centering
    \renewcommand\arraystretch{1.5}
    \caption{Parameters of the gauge ensemble. Also listed are the single-particle masses that are required in this study.}
    \label{tab:config}
    \begin{ruledtabular}
        \begin{tabular}{lcccccccccc}
            $L^3 \times T$    & $\beta$ & $a_t^{-1}\,\mathrm{(GeV)}$ & $\xi$      & $N_\mathrm{cfg}$ & $N_V$ & $m_{\eta_s}\,\mathrm{(MeV)}$ & 
            $m_{\eta_{(1)}}\,\mathrm{(MeV)}$ & $m_\phi\,\mathrm{(MeV)}$ & $m_{f_0^{(1)}}\,\rm{(MeV)}$ & $m_{f_0^{(2)}}\,\rm{(MeV)}$        
            \\
            $16^3 \times 128$ & $2.4$     & $6.66(5) $       & $\sim 5.0$ &  $4832$  & $70$ &  $693.1(3)$   &   
            $783(6)$          & $1027(1)$ & $1296(20)$~\cite{Gui:2026adh}       & $1768(48)$~\cite{Gui:2026adh}            
            \\
            
        \end{tabular}
    \end{ruledtabular}
\end{table*}
\paragraph{Lattice setup and interpolating operators---}
The $N_f=1$ gauge ensemble we use are generated on a $L^3\times T=16^3\times 128$ anisotropic lattice with the anisotropy $\xi=a_s/a_t\approx 5.0$, where $a_{s(t)}$ refers to the spatial (temporal) lattice spacing and $a_t^{-1}$ is set to be 6.66(5) GeV~\cite{Shi:2024fyv,Gui:2026adh}. The bare strange quark mass parameter is tuned to give the pseudoscalar meson mass (from the connected quark diagram only) $m_{\eta_{s}}=686(4)~\mathrm{MeV}$, which is determined by the HPQCD collaboration~\cite{Hatton:2020qhk}. The working gauge ensemble is a set of $N_\mathrm{conf}=4832$ gauge configurations, which is large enough to obtain acceptable signal-to-noise ratios of physical observables.
The final gauge ensemble gives $m_{\eta_s}=693.1(3)\,\rm{MeV}$ and the vector meson mass $m_\phi=1027(1)\,\rm{MeV}$, signaling the closeness of the bare strange quark mass parameter to the real one. In principle, the full propagator (the correlation function) of the pseudoscalar mesons in the $N_f=1$ QCD must include the disconnected (quark annihilation) diagram. In dealing with the quark annihilation diagrams, we adopt the distillation method~\cite{Peardon:2009gh} to do the quark field smearing, and to calculate the all-to-all strange quark propagators (perambulators) in the $N_V=70$ dimensional Laplacian Heaviside subspace (LHS). Throughout this work, the interpolating operators involving quark fields are built from the LHS smeared ones. After considering the disconnected diagrams, we obtain the mass value $m_{\eta_{(1)}}=783(6)\,\rm{MeV}$ for the lightest $s\bar{s}$ pseudoscalar meson $\eta_{(1)}$ (We use the notation $\eta_{(1)}$ for the true $N_f=1$ pseudoscalar meson to differentiate from the unphysical state $\eta_s$ that is extracted from the connected diagrams). By using both $s\bar{s}$ operators and the gluonic operators (see below), we obtain the lowest two scalar meson states of masses $m_{f_0^{(1)}}=1296(20)\,\rm{MeV}$ and $m_{f_0^{(2)}}=1768(48)\,\rm{MeV}$~\cite{Gui:2026adh}, respectively. The parameters of the gauge ensemble and meson masses relevant to this study are collected in Table~\ref{tab:config}. In this work, we focus on the pseudoscalar systems including single-hadron and multihadron states whose masses (energies) are below 2.6 GeV. For one-meson states, we will consider the $\eta_{(1)}$ and its radially excited states, the lowest pseudoscalar glueball and the lowest $s\bar{s}g$ hybrid state. According to the mass values in Table~\ref{tab:config}, the lowest multi-meson states of quantum numbers $J^{PC}=0^{-+}$ are $\phi\phi(L=1)$, $f_0^{(1)}\eta_{(1)}$, $f_0^{(2)}\eta_{(1)}$ and $3\eta_{(1)}$
with energies below 2.6 GeV. 

 In order to access $\eta_{(1)}$ and its radially excited states, we use several operators like $\bar{s}(\vec{x})\gamma_5W(\vec{x},\vec{y}) s(\vec{y})$, where $W(\vec{x},\vec{y})$ refers to Wilson lines of spatial extensions $|\vec{x}-\vec{y}|/a_s=0,1,2$. We also use another pseudoscalar operator $\mathcal{O}_h=\bar{s}\gamma_iB_i s$, where $B_i=\epsilon_{ijk}D_jD_k$ is the chromomagnetic field strength operator with $D_{j,k}$ being the covariant derivative. We first calculate the $4\times 4$ matrix of these operators and then solve the related generalized eigenvalue problem (GEVP) to obtain three 
 optimized operators, namely, $\mathcal{O}_\eta$, $\mathcal{O}_{\eta*}$ and $\mathcal{O}_H$ that couple most to $\eta_{(1)}$, a state of mass around 1.8 GeV and a state of mass 2.6 GeV, respectively. We also tried to build quark bilinear pseudoscalar operators involving up to three covariant derivatives following the strategy in Ref.~\cite{Dudek:2010wm} and found that the optimized operators have similar properties, but their correlation functions are less precise, so we discard this build-up in this study. The quark bilinear operators for the vector meson $\phi$ and the scalar meson $f_0$ take the form $\mathcal{O}_{\phi,f_0}^{(i)}=\bar{s}\Gamma_{\phi,f_0}^{(i)} s$ with $\Gamma_\phi^i=\gamma_i$ and $\Gamma_{f_0}=1$. We also need both scalar and pseudoscalar gluonic operators since the two-meson states made up of $\eta_{(1)}$ and a scalar glueball in $S$-wave (the relative orbital angular momentum is $L=0$) have the quantum numbers $J^{PC}=0^{-+}$. We adopt the strategy in Refs.~\cite{Morningstar:1999rf,Chen:2005mg} to get the optimized glueball operators $\mathcal{O}_{G_{0^\pm}}$ that couple most to the lowest states, respectively. 

The two-meson operators involved in this study are $\mathcal{O}_{M_1 M_2}=\mathcal{O}_{M_1}\circ \mathcal{O}_{M_2}$, where the meson combination $M_1 M_2$ refers to $\phi\phi$, $G_{0^+}\eta_{(1)}$ and $f_0\eta_{(1)}$ (Here we use $\mathcal{O}_\eta=\bar{s}\gamma_5 s$ for $\eta_{(1)}$), and the symbol `$\circ$' means the specific combinations of the indices of $\mathcal{O}_{M}$ and the momentum configurations if any. For the scalar-pseudoscalar combinations, we project the individual operators $\mathcal{O}_M$ to their rest frame. For the $\phi\phi$ operator, the two $\mathcal{O}_\phi^i$ are projected to have the minimum non-zero momentum on the lattice, since the two $\phi$'s are in relative $P$-wave ($L=1$). For other momentum configurations, the non-interacting energies of the two mesons will exceed 2.6 GeV. For the $3\eta_{(1)}$ state in relative $S$-waves, we consider the $3\eta$ operator $\mathcal{O}_{3\eta}=\mathcal{O}_{\eta}\mathcal{O}_{\eta}\mathcal{O}_\eta$. Finally, we have an operator set  
 \begin{eqnarray}\label{eq:operator-set}
     \mathcal{S}&=&\{\mathcal{O}_\eta, \mathcal{O}_{\eta^*},\mathcal{O}_H, \mathcal{O}_{\phi\phi},\mathcal{O}_{f_0\eta},\mathcal{O}_{G_{0^+}\eta},\mathcal{O}_{G_{0^-}},\mathcal{O}_{3\eta}\}\nonumber\\
     &\equiv& \{\mathcal{O}_m,~m=0,1,\ldots,7\}
 \end{eqnarray}
 which is the basis for our follow-up study.

\begin{figure*}[t]
  \centering
    \subfloat[]{
     \includegraphics[width=0.35\linewidth]{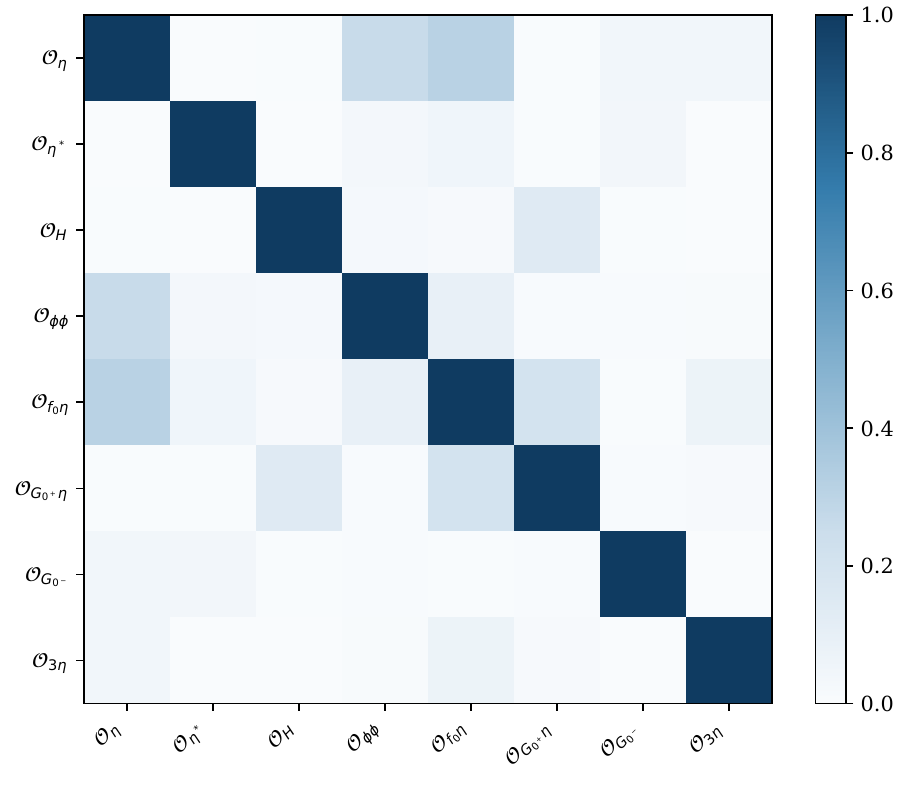}\label{fig:corr-a}}
    \subfloat[]{
     \includegraphics[width=0.61\linewidth]{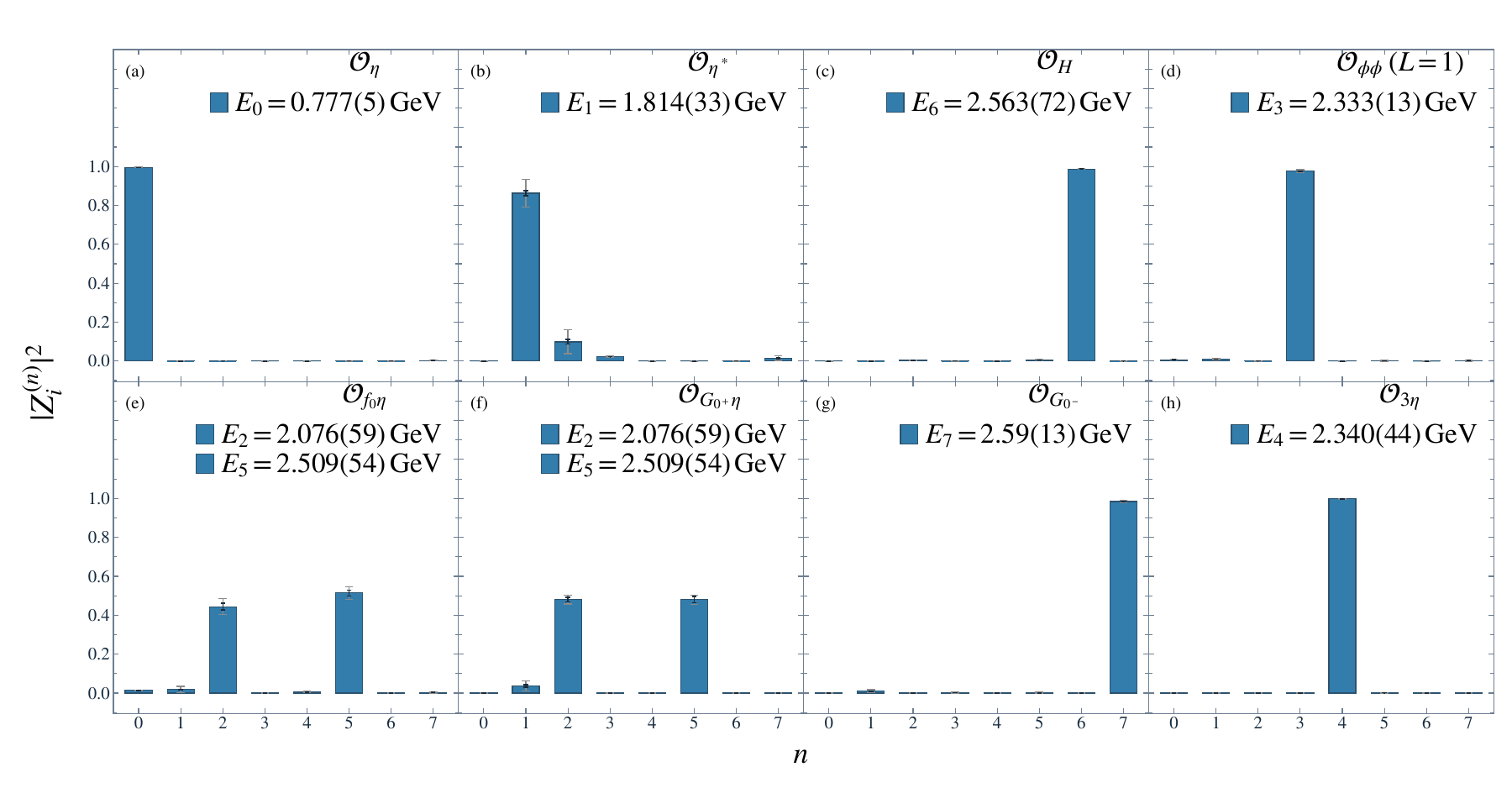}\label{fig:corr-b}}    
  \caption{(a) Normalized correlation matrix $w_{mn}(t)$ at $t = 4a_t$.  (b) Normalized squared overlaps $|Z_i^{(n)}|^2$
of each operator across
the eight states. Inner and outer error bars indicate statistical and combined uncertainties, respectively. Annotated energies
correspond to the dominant overlaps. }
  \label{fig:corr}
\end{figure*}

\paragraph{Energy eigenstates and operator couplings---} 
We calculate the $8\times8$ correlation matrix 
\begin{equation}
    C_{ij}(t)=\langle\Omega|\mathcal{O}_i(t)\mathcal{O}_j^\dagger(0)|\Omega\rangle=\sum\limits_n \frac{\mathcal{Z}_i^{(n)}\mathcal{Z}_j^{(n)*}}{2E_n}e^{-E_n t}
\end{equation}
of the operator set $\mathcal{S}$ in Eq.~\ref{eq:operator-set}, where $\mathcal{Z}_i^{(n)}=\langle\Omega|\mathcal{O}_i|n\rangle$ is the coupling of $\mathcal{O}_i$ to the energy eigenstate $|n\rangle$. All Wick contractions are retained except those containing
a self-contracted quark loop at a single $\phi$ insertion,
which are omitted under the OZI rule. The schematic diagrams of Wick's contractions are presented in the Supplemental Materials. The relative magnitudes $w_{ij}(t)=\frac{C_{ij}(t)}{\sqrt{C_{ii}(t)C_{jj}(t)}}$ of the correlation functions, defined by 
at $t/a_t=4$ are visualized in Fig.~\ref{fig:corr-a}. It is seen that $\mathcal{O}_\eta$ has substantial correlations with $\mathcal{O}_{\phi\phi}$ and $\mathcal{O}_{f_0\eta}$. On the other hand, there is a strong coupling between $\mathcal{O}_{f_0\eta}$ and $\mathcal{O}_{G_{0^+}\eta}$, which is attributed to the strong correlation between $\mathcal{O}_{G_0^+}$ and $\mathcal{O}_{f_0}$ that has been observed in Ref.~\cite{Gui:2026adh}. Remarkably, the pseudoscalar glueball operator $\mathcal{O}_{G_{0^-}}$ almost decouples from other operators. 
We then solve the GEVP
\begin{equation}
    C_{ij}(t_d) v^{(n)}_j=\lambda^{(n)}(t_d-t_0) C_{ij}(t_0)v^{(n)}_j 
\end{equation}
at the reference-time pairs specified below to obtain eight
eigenvectors $\{v^{(n)}_i, n=0,1,\ldots,7\}$. These eigenvectors give eight optimized operators $\{\mathcal{O}^{(n)},n=0,1,\ldots, 7\}$, which are expected to couple to specific eigenstates $|n\rangle$ of the lattice Hamiltonian. By fitting the correlation functions of these operators, 
\begin{equation}
    \bar{C}_{nn}(t)=\langle \Omega|\mathcal{O}^{(n)}(t)\mathcal{O}^{(n),\dagger}(0)|\Omega\rangle\equiv v^{*(n)}_iC_{ij}(t)v^{(n)}_j.
\end{equation}
Fits with one or two mass terms yield the energies $E_n$ in Table \ref{tab:correspondence}. With $v^{(n)\dagger} C(t_0)v^{(n)} = 1$, the spectral-overlap magnitudes are estimated in the forward-propagation limit as
\begin{equation}
    |\mathcal{Z}_i^{(n)}|=\sqrt{2E_n} |C_{ij}(t_0)v^{(n)}_j|e^{E_n t_0/2}
\end{equation}
Fig.~\ref{fig:corr-b} displays the normalized squared overlaps $|Z_i^{(n)}|^2\equiv |\mathcal{Z}_i^{(n)}|^2/\sum_{m=0}^7|\mathcal{Z}_i^{(m)}|^2$. The errors of $E_n$ and $Z_i^{(n)}$ are estimated through the Bayesian Akaike information criterion (BAIC)~\cite{NeilSitison2024} after considering the variance of $t_0$ and the fit time window $t\in [t_\mathrm{min},t_\mathrm{max}]$ (see \hyperref[sec:fit-average]{Secs.~S4} and \hyperref[sec:supp-overlaps]{S5} of the Supplemental Materials for details). The energy analysis uses
$(t_0, t_d)/a_t = (1, 2),(2, 3)$, whereas the overlap analysis
uses $(t_0, t_d)/a_t = (1, 2),(1, 3),(2, 3),(2, 4)$. The reference
pairs receive equal weights within each analysis.
\begin{table}[t]
\centering
\caption{
Energy levels of the pseudoscalar system from the
eight-operator analysis. The principal interpolators and
suggested state assignments are also listed.
Energies are converted using $a_t^{-1}=6.66$ GeV.
Parentheses denote combined statistical and analysis
uncertainties; the common scale uncertainty from
$a_t^{-1}=6.66(5)$ GeV is not included.
The last column lists reference energies based on the
single-hadron inputs in Table~\ref{tab:config}.
For multihadron entries, only the central noninteracting
reference energies are quoted.
}
\label{tab:correspondence}
\begin{ruledtabular}
\begin{tabular}{lclcc}
$|n\rangle$ & Principal & $E_n$ & State & $E_n^{(0)}$ \\
& operator & (GeV) & & (GeV) \\
\hline
$|0\rangle$ & $\mathcal{O}_0\,(\mathcal{O}_{\eta})$
& $0.777(5)$ & $\eta_{(1)}$ & $0.783$ \\
$|1\rangle$ & $\mathcal{O}_1\,(\mathcal{O}_{\eta^*})$
& $1.814(33)$ & $\eta_{(1)}^*$ & --- \\
$|2\rangle$ & $\mathcal{O}_4\,(\mathcal{O}_{f_0\eta})$,
$\mathcal{O}_5\,(\mathcal{O}_{G_{0^+}\eta})$
& $2.076(59)$ & $f_0^{(1)}\eta_{(1)}$ & $2.079$ \\
$|3\rangle$ & $\mathcal{O}_3\,(\mathcal{O}_{\phi\phi})$
& $2.333(13)$ & $\phi\phi\,(L=1)$ & $2.304$ \\
$|4\rangle$ & $\mathcal{O}_7\,(\mathcal{O}_{3\eta})$
& $2.340(44)$ & $3\eta_{(1)}$ & $2.35$ \\
$|5\rangle$ & $\mathcal{O}_4\,(\mathcal{O}_{f_0\eta})$,
$\mathcal{O}_5\,(\mathcal{O}_{G_{0^+}\eta})$
& $2.509(54)$ & $f_0^{(2)}\eta_{(1)}$ & $2.55$ \\
$|6\rangle$ & $\mathcal{O}_2\,(\mathcal{O}_{H})$
& $2.563(72)$ & --- & --- \\
$|7\rangle$ & $\mathcal{O}_6\,(\mathcal{O}_{G_{0^-}})$
& $2.59(13)$ & $G_{0^-}$ & --- \\
\end{tabular}
\end{ruledtabular}
\end{table}

As shown Fig.~\ref{fig:corr-b}, the states $|0\rangle$ and $|1\rangle$ couple most to $\mathcal{O}_\eta$ and $\mathcal{O}_{\eta^*}$, respectively, and can be taken as $\eta_{(1)}$ and its first excited state. We notice that a previous $N_f=2+1$ lattice QCD study obtains an isoscalar pseudoscalar meson with a similar mass and a predominant $s\bar{s}$ component~\cite{Dudek:2013yja}. The state $|3\rangle$ is mainly a $\phi\phi(L=1)$ state since it couples most to $\mathcal{O}_{\phi\phi}$ and has an energy of $2.333(13)$ GeV close to the non-interacting $\phi\phi(L=1)$ energy $E^{(0)}_3=2E_\phi=2.304$~GeV. The state $|4\rangle$ is mainly a $3\eta_{(1)}$ state because it couples predominantly to $\mathcal{O}_{3\eta}$ and has an energy $E_4=2.340(44)$ close to $3m_{\eta_{(1)}}$. The states $|2\rangle$ and $|5\rangle$ have energies close to $m_{\eta_{(1)}}+m_{f_0^{(1)}}$ and $m_{\eta_{(1)}}+m_{f_0^{(2)}}$, respectively. Both states couple substantially to $\mathcal{O}_{f_0\eta}$ and $\mathcal{O}_{G_{0^+}\eta}$ because of the strong scalar glueball-$s\bar{s}$ mixing that results in two scalar mass eigenstates $f_0^{(1)}$ and $f_0^{(2)}$~\cite{Gui:2026adh}. Therefore, $|2\rangle$ and $5\rangle$ are mainly $f_0^{(1)}\eta_{(1)}$ and $f_0^{(2)}\eta_{(1)}$ states, respectively. The state $|6\rangle$ couples most strongly to $\mathcal{O}_H$ and has a mass around 2.5 GeV.

\begin{figure}[t]
	\centering
    \IfFileExists{figures/GEVPcomparison.pdf}{%
        \includegraphics[width=0.95\linewidth]{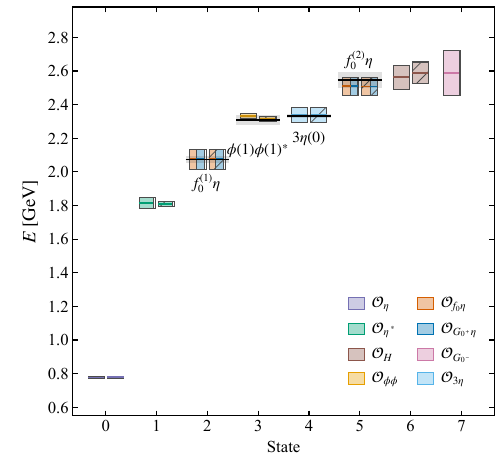}%
    }{%
        \IfFileExists{figures/GEVPcomparison.pdf}{%
            \includegraphics[width=0.8\linewidth]{figure/GEVPcomparison.pdf}%
        }{%
            \PackageWarningNoLine{figure-assets}{Missing original asset: figures/GEVPcomparison.pdf}%
            \fbox{\parbox[c][1.65in][c]{0.75\linewidth}{\centering
            Original figure not supplied\\[1ex]
            \texttt{figures/GEVPcomparison.pdf}}}%
        }%
    }
	\caption{Spectra with (left, unhatched) and without (right,
hatched) the pseudoscalar glueball operator $O_{G_{0^{-}}}$. Box half-heights indicate combined analysis uncertainties. Colors identify the operators shown in the legend. Black lines and gray
bands show noninteracting reference energies and their input
uncertainties. }
	\label{fig:comparison}
\end{figure}

The most striking observation is that the state $|7\rangle$ couples almost exclusively to $\mathcal{O}_{G_{0^-}}$ and has a mass $2.59(13)$~GeV that is close to the pseudoscalar glueball mass predicted by the quenched lattice QCD studies~\cite{Morningstar:1999rf,Chen:2005mg,Gui:2019dtm,Athenodorou:2020ani}. Therefore, this state is predominantly a pseudoscalar glueball. In order to check its decoupling from other operators, we perform a GEVP analysis of the correlation matrix of operator set $\mathcal{S}$ after excluding $\mathcal{O}_{G_{0^-}}$ and then compare the resulting energy levels (right boxes) with $\{E_n,n=0,1,\ldots,7\}$ (left boxes) in Fig.~\ref{fig:comparison}, with the horizontal lines indicating the non-interacting energies of multi-hadron states. It is clearly seen that the energies almost do not change with the inclusion of $\mathcal{O}_{G_{0^-}}$ or not.   

The almost decouple of $\mathcal{O}_{G_{0^-}}$ from $\eta_{(1)}$ ($|0\rangle$) and its excited state ($|1\rangle$) is understood as follows. The the leading term of the small-$a$ ($a$ is the lattice spacing) expansion of $\mathcal{O}_{G^{-}}$ is $\mathcal{O}_{G_{0^-}}\sim \epsilon_{ijk} \mathrm{Tr} B_i D_j B_k$~\cite{Sun:2017ipk,Chen:2005qb}.  
Purely qualitatively, after acting $\mathcal{O}_{G_{0^-}}(0)$ on the vacuum state $|\Omega\rangle$, we have 
\begin{eqnarray}
    \mathcal{O}_{G_{0^-}}^\dagger(0)|\Omega\rangle&\sim& \int_{\vec{k}} Z(k^2) k^2 \left[\vec{k} \cdot (\vec{\epsilon}_{\lambda_1}(\vec{k})\times \vec{\epsilon}_{\lambda_2}(-\vec{k}))\right]\nonumber\\
    &&\times|g(\vec{k},\lambda_1)g(-\vec{k},\lambda_2)\rangle, 
\end{eqnarray}
where $|g(\vec{k},\lambda_1)g(-\vec{k},\lambda_2)\rangle$ is the leading Fock state of two gluons with momenta $\pm \vec{k}$ and polarizations $\epsilon_{\lambda_{1,2}}(\pm\vec{k})$, respectively, and $\vec{k} \cdot (\vec{\epsilon}_{\lambda_1}(\vec{k})\times \vec{\epsilon}_{\lambda_2}(-\vec{k}))$ is the corresponding wave function in the momentum space, indicating the relative $P$-wave of the two gluons. Since $\mathcal{O}_{G_{0^-}}(0)$ couples almost exclusively to $|7\rangle$ and accesses its dominant pseudoscalar glueball component $G_{0^-}$, the leading component of $G_{0^-}$ can be viewed as two gluons in a relative $P$-wave. This agrees qualitatively with the observation of a previous lattice study that, in the Coulomb gauge, the two-gluon Bethe-Salpeter wave function of $G_{0^-}$ does exhibit a $P$-wave feature~\cite{Chen:2021dvn}. However, for a light pseudoscalar $q\bar{q}$ meson ($\eta$ states), the helicity of the $q\bar{q}$ pair is zero (The chirality is $\pm 2$ in the chiral limit); its coupling to gluons is suppressed by the quark mass due to the vector-like quark-gluon interaction in perturbative QCD. This explains to some extent the very weak coupling of $\mathcal{O}_{G_{0^-}}$ to $\eta$ states. 

People sometimes argue that the flavor singlet pseudoscalar meson (the physical state $\eta'$) has a large gluonic component with regard to the large matrix element $\langle \Omega|q(0)|\eta'\rangle$, where $q(x)$ is the topological charge density $q(x)=\frac{\alpha_s}{8\pi}G_{\mu\nu}^a(x)\tilde{G}^{a,\mu\nu}(x)$. Intuitively, $q(x)$ can be decomposed as $q(x)=q^\mathrm{(top)}(x)+q^\mathrm{(pert.)}$, where $q^\mathrm{(top)}(x)$ is the long-range nonperturbative part reflecting the nontrivial topology of the QCD vacuum, and $q^\mathrm{(pert.)}(x)$ is the perturbative short-range fluctuation that can excite gluons from the vacuum. Although it generates pseudoscalar glueball states similarly to $\mathcal{O}_{G_{0^-}}$, the coupling of $q^\mathrm{(pert.)}(x)$ to $\eta'$ is suppressed following the logic discussed above. Actually, according to the anomalous axial vector current relation $\partial_\mu j_5^\mu(x)=2N_f q(x)$ in the chiral limit, where $j_5^\mu=\sum\limits_{i=1}^{N_f}\bar{\psi}_i\gamma^\mu \gamma_5 \psi_i$, the non-zero matrix element $\langle \Omega|q(0)|\eta'\rangle$ comes mainly from 
\begin{equation}
    \langle\Omega|q^\mathrm{(topo)}(0)|\eta'\rangle\approx\frac{1}{2N_f}\langle \Omega|\partial_\mu j^\mu_5(0)|\eta'\rangle=\frac{m_{\eta'}^2f_{\eta'}}{2\sqrt{N_f}},
\end{equation}
where $m_{\eta'}$ and $f_{\eta'}$ are the mass and decay constant of $\eta'$. This matrix element is equivalent to the topology-induced $q^\mathrm{(topo)}-\eta'$ coupling introduced to the chiral effective field theory of pseudoscalar mesons after considering the $\mathrm{U}_A(1)$ anomaly, where $q^\mathrm{(topo)}$ has no kinetic energy term and does not correspond to intermediate states~\cite{Bass:2018xmz}. This $q^\mathrm{(topo)}-\eta'$ term reflects the coupling between chirality $\pm2$ quark-antiquark pairs and chirality zero gauge fields and reproduces the Witten-Veneziano mechanism for the origin of $\eta'$ mass~\cite{Witten:1979vv,Veneziano:1979ec,Bass:2018xmz}. This coupling may explain
the large production rates of $\eta$ mesons in $J/\psi$ radiative decay~\cite{Gui:2019dtm,Jiang:2022gnd}, but does not mean a large glueball component in $\eta'$. 


\paragraph{Discussion---} In the presence of dynamical quarks, we observe a state (the state $|7\rangle$ and labeled by $X$ from now on) of a mass 2.59(13) GeV, which couples almost exclusively to the pseudoscalar glueball operators. Therefore, $X$ can be taken as a state dominated by the pseudoscalar glueball. The present result is obtained at a single lattice spacing;
the lattice-spacing dependence observed in the quenched study~\cite{Gui:2019dtm} suggests that the mass of $X$ may
decrease further toward the continuum limit. A previous $N_f=2$ lattice QCD study also shows that the $\eta$-glueball mixing is weak, with a tiny mixing angle $|\theta|\approx 3.46(46)^\circ$~\cite{Jiang:2022ffl}.  
This explains to some extent that the mass of the pseudoscalar glueball calculated in full-QCD lattice calculations has little unquenched effects in the presence of dynamical quarks~\cite{Gregory:2012hu,Sun:2017ipk,Chen:2021dvn,Athenodorou:2023ntf}. 
If $X$ corresponds to $X(2370)$ observed by BESIII,  this phenomenon complies with the experimental observation that $X(2370)$ is an isolate structure in the energy region from 2.2 GeV to $m_{\eta_c}$ of the $K_S^0K_S^0\eta', K_S^0K_S^0\eta, K_S^0K_S^0\pi^0, \pi^0\pi^0\eta$ systems in $J/\psi$ radiative decays~\cite{Huang:2025pyv,BESIII:2026mvn}. Intuitively, a substantial mixing would result in two nearby structures in this energy region. In the meantime, the weak couplings of $X$ to all the multi-hadron operators involved in this work hint at no dominant decay modes of $X$. This is compatible with the decay properties of $X(2370)$. 
This is in striking contrast to the case of the $\rho$ resonance, where $\pi\pi$ operators and $\rho$ operators couple strongly; the $\pi\pi$ energy approaches the resonant energy region.


If $X(2370)$ is a candidate for the glueball dominant state $X$, its large production rate $\mathrm{Br}(J/\psi\to \gamma X)$ of $X$ is much larger than the that of the pure pseudoscalar $\mathrm{Br}(J/\psi\to \gamma G_{0^-})=2.3(9)\times 10^{-4}$ predicted from lattice QCD in the quenched approximation~\cite{Gui:2019dtm}. This inconsistency can be eliminated after considering the mixing  between the pseudoscalar glueball and charmonium~\cite{Zhang:2021xvl,Qin:2017qes}. Recent phenomenological studies indicate that even a very small mixing angle between the pseudoscalar glueball and charmonium can enhance the production rate of $X$ to $\mathcal{O}(10^{-3})$~\cite{Chen:2026lki,Zhu:2026zju}.  


\paragraph{Summary---} 
We calculate the spectrum of pseudoscalar systems below 2.6 GeV in lattice QCD with one flavor of dynamical strange quarks. The interpolating operators involved in the calculation resemble the $\eta$ ($q\bar{q}$) mesons, $\phi\phi$ states, $f_0\eta$ states, scalar glueball-$\eta$ states, the pseudoscalar glueball, and $\eta\eta\eta$ state. 
All the derived finite volume energy levels have  one-by-one correspondences to the energies of expected one-particle or multi-meson states. We observe a state $X$ of an energy around 2.6 GeV couples almost exclusively to the pseudoscalar glueball operator. In the meantime, the pseudoscalar glueball operator couples little to other states. The state $X$ can be taken as a glueball-dominant state. The physical implication of our results is that the pseudoscalar glueball mixes weakly with light pseudoscalar mesons ($q\bar{q}$ states) and has no dominant decay modes. If $X(2370)$ is assigned to be the $X$ state we observe, its properties, such as its decay patterns and its isolated appearance in the energy region from 2.2 GeV to $m_{\eta_c}$, can be understood. The much larger production rate of $X(2370)$ than that of the pure pseudoscalar glueball in $J/\psi$ radiative decay can be attributed to the mixing between the pseudoscalar glueball and charmonium. Our results support BESIII's claim that $X(2370)$ is dominated by the lightest pseudoscalar glueball. 

We would like to stress that this study is a proof-of-concept investigation and the results are qualitative, since the calculation is performed with $N_f=1$ flavor of strange sea quarks on a single lattice spacing. A more sophisticated study is desired (although very challenging) in $N_f=2+1+1$ lattice QCD with multiple pion masses and lattice spacings for chiral and continuum extrapolation.    

\begin{acknowledgments}
\paragraph{Acknowledgments.---}
This work is supported by the National Key Research and Development Program of China under Grant No.\,2025YFB3003602 and the National Natural Science Foundation of China (NSFC) under Grant Nos.~12293060, 12293065, 12293061 and 12675103. WS is also supported by the Chinese Academy of Sciences under Grant No.~YSBR-101. 
The Chroma software system~\cite{Edwards:2004sx}, QUDA library~\cite{Clark:2009wm,Babich:2011np},
and PyQUDA package~\cite{Jiang:2024lto} are acknowledged. 
The computations were performed on the HPC clusters at the Institute of High Energy Physics (Beijing), China Spallation Neutron Source (Dongguan), and the ORISE computing environment.  
\end{acknowledgments}

\bibliography{ref}

@article{BESIII:2016fbr,
    author = "Ablikim, Medina and others",
    collaboration = "BESIII",
    title = "{Observation of an anomalous line shape of the $\eta^{\prime}\pi^{+}\pi^{-}$ mass spectrum near the $p\bar{p}$ mass threshold in $J/\psi\rightarrow\gamma\eta^{\prime}\pi^{+}\pi^{-}$}",
    eprint = "1603.09653",
    archivePrefix = "arXiv",
    primaryClass = "hep-ex",
    doi = "10.1103/PhysRevLett.117.042002",
    journal = "Phys. Rev. Lett.",
    volume = "117",
    number = "4",
    pages = "042002",
    year = "2016"
}

@article{BESIII:2010gmv,
    author = "Ablikim, M. and others",
    collaboration = "BESIII",
    title = "{Confirmation of the $X(1835)$ and observation of the resonances $X(2120)$ and $X(2370)$ in $J/\psi\to \gamma \pi^+\pi^-\eta^\prime$}",
    eprint = "1012.3510",
    archivePrefix = "arXiv",
    primaryClass = "hep-ex",
    doi = "10.1103/PhysRevLett.106.072002",
    journal = "Phys. Rev. Lett.",
    volume = "106",
    pages = "072002",
    year = "2011"
}

@article{BESIII:2019wkp,
    author = "Ablikim, M. and others",
    collaboration = "BESIII",
    title = "{Observation of $X(2370)$ and search for X(2120) in $J/\psi \rightarrow \gamma K{\bar{K}} \eta '$}",
    eprint = "1912.11253",
    archivePrefix = "arXiv",
    primaryClass = "hep-ex",
    doi = "10.1140/epjc/s10052-020-8078-4",
    journal = "Eur. Phys. J. C",
    volume = "80",
    number = "8",
    pages = "746",
    year = "2020"
}

@article{BESIII:2023wfi,
    author = "Ablikim, Medina and others",
    collaboration = "BESIII",
    title = "{Determination of Spin-Parity Quantum Numbers of $X(2370)$ as $0^{-+}$ from $J/\psi\to \gamma K_S^0K_S^0\eta'$}",
    eprint = "2312.05324",
    archivePrefix = "arXiv",
    primaryClass = "hep-ex",
    doi = "10.1103/PhysRevLett.132.181901",
    journal = "Phys. Rev. Lett.",
    volume = "132",
    number = "18",
    pages = "181901",
    year = "2024"
}

@article{Huang:2025pyv,
    author = "Huang, Yanping and Jin, Shan and Zhang, Peng",
    title = "{Discovery of a glueball-like particle $X(2370)$ at BESIII}",
    eprint = "2503.13286",
    archivePrefix = "arXiv",
    primaryClass = "hep-ex",
    doi = "10.1142/S0217751X25300078",
    journal = "Int. J. Mod. Phys. A",
    volume = "40",
    number = "19",
    pages = "2530007",
    year = "2025"
}

@article{Morningstar:1999rf,
    author = "Morningstar, Colin J. and Peardon, Mike J.",
    title = "{The Glueball spectrum from an anisotropic lattice study}",
    eprint = "hep-lat/9901004",
    archivePrefix = "arXiv",
    reportNumber = "UCSD-PTH-98-36, HLRZ-1998-62",
    doi = "10.1103/PhysRevD.60.034509",
    journal = "Phys. Rev. D",
    volume = "60",
    pages = "034509",
    year = "1999"
}

@article{Chen:2005mg,
    author = "Chen, Y. and others",
    title = "{Glueball spectrum and matrix elements on anisotropic lattices}",
    eprint = "hep-lat/0510074",
    archivePrefix = "arXiv",
    reportNumber = "UK-05-09, BIHEP-TH-05-15, JLAB-THY-05-456",
    doi = "10.1103/PhysRevD.73.014516",
    journal = "Phys. Rev. D",
    volume = "73",
    pages = "014516",
    year = "2006"
}

@article{Gui:2019dtm,
    author = "Gui, Long-Cheng and Dong, Jia-Mei and Chen, Ying and Yang, Yi-Bo",
    title = "{Study of the pseudoscalar glueball in $J/\psi$ radiative decays}",
    eprint = "1906.03666",
    archivePrefix = "arXiv",
    primaryClass = "hep-lat",
    doi = "10.1103/PhysRevD.100.054511",
    journal = "Phys. Rev. D",
    volume = "100",
    number = "5",
    pages = "054511",
    year = "2019"
}

@article{Athenodorou:2020ani,
    author = "Athenodorou, Andreas and Teper, Michael",
    title = "{The glueball spectrum of SU(3) gauge theory in 3 + 1 dimensions}",
    eprint = "2007.06422",
    archivePrefix = "arXiv",
    primaryClass = "hep-lat",
    doi = "10.1007/JHEP11(2020)172",
    journal = "JHEP",
    volume = "11",
    pages = "172",
    year = "2020"
}

@article{Gregory:2012hu,
    author = "Gregory, E. and Irving, A. and Lucini, B. and McNeile, C. and Rago, A. and Richards, C. and Rinaldi, E.",
    title = "{Towards the glueball spectrum from unquenched lattice QCD}",
    eprint = "1208.1858",
    archivePrefix = "arXiv",
    primaryClass = "hep-lat",
    doi = "10.1007/JHEP10(2012)170",
    journal = "JHEP",
    volume = "10",
    pages = "170",
    year = "2012"
}

@article{Sun:2017ipk,
    author = "Sun, Wei and Gui, Long-Cheng and Chen, Ying and Gong, Ming and Liu, Chuan and Liu, Yu-Bin and Liu, Zhaofeng and Ma, Jian-Ping and Zhang, Jian-Bo",
    title = "{Glueball spectrum from $N_f=2$ lattice QCD study on anisotropic lattices}",
    eprint = "1702.08174",
    archivePrefix = "arXiv",
    primaryClass = "hep-lat",
    doi = "10.1088/1674-1137/42/9/093103",
    journal = "Chin. Phys. C",
    volume = "42",
    number = "9",
    pages = "093103",
    year = "2018"
}

@article{Chen:2021dvn,
    author = "Chen, Feiyu and Jiang, Xiangyu and Chen, Ying and Liu, Keh-Fei and Sun, Wei and Yang, Yi-Bo",
    title = "{Glueballs at physical pion mass}",
    eprint = "2111.11929",
    archivePrefix = "arXiv",
    primaryClass = "hep-lat",
    doi = "10.1088/1674-1137/accc1c",
    journal = "Chin. Phys. C",
    volume = "47",
    number = "6",
    pages = "063108",
    year = "2023"
}

@misc{Athenodorou:2023ntf,
    author = "Athenodorou, Andreas and Finkenrath, Jacob and Lantos, Adam and Teper, Michael",
    title = "{Glueball Spectrum with four light dynamical fermions}",
    eprint = "2308.10054",
    archivePrefix = "arXiv",
    primaryClass = "hep-lat",
    month = "8",
    year = "2023"
}

@article{Zhang:2021xvl,
    author = "Zhang, Renqiang and Sun, Wei and Chen, Ying and Gong, Ming and Gui, Long-Cheng and Liu, Zhaofeng",
    title = "{The glueball content of $\eta_c$}",
    eprint = "2107.12749",
    archivePrefix = "arXiv",
    primaryClass = "hep-lat",
    doi = "10.1016/j.physletb.2022.136960",
    journal = "Phys. Lett. B",
    volume = "827",
    pages = "136960",
    year = "2022"
}

@article{Jiang:2022gnd,
    author = "Jiang, Xiangyu and Chen, Feiyu and Chen, Ying and Gong, Ming and Li, Ning and Liu, Zhaofeng and Sun, Wei and Zhang, Renqiang",
    title = "{Radiative Decay Width of $J/\psi\to\gamma\eta_{(2)}$ from $N_f=2$ Lattice QCD}",
    eprint = "2206.02724",
    archivePrefix = "arXiv",
    primaryClass = "hep-lat",
    doi = "10.1103/PhysRevLett.130.061901",
    journal = "Phys. Rev. Lett.",
    volume = "130",
    number = "6",
    pages = "061901",
    year = "2023"
}

@article{Bass:2018xmz,
    author = "Bass, Steven D. and Moskal, Pawel",
    title = "{$\eta'$ and $\eta$ mesons with connection to anomalous glue}",
    eprint = "1810.12290",
    archivePrefix = "arXiv",
    primaryClass = "hep-ph",
    doi = "10.1103/RevModPhys.91.015003",
    journal = "Rev. Mod. Phys.",
    volume = "91",
    number = "1",
    pages = "015003",
    year = "2019"
}

@article{Qin:2017qes,
    author = "Qin, Wen and Zhao, Qiang and Zhong, Xian-Hui",
    title = "{Revisiting the pseudoscalar meson and glueball mixing and key issues in the search for a pseudoscalar glueball state}",
    eprint = "1712.02550",
    archivePrefix = "arXiv",
    primaryClass = "hep-ph",
    doi = "10.1103/PhysRevD.97.096002",
    journal = "Phys. Rev. D",
    volume = "97",
    number = "9",
    pages = "096002",
    year = "2018"
}

@article{BESIII:2026mvn,
    author = "Ablikim, Medina and others",
    collaboration = "BESIII",
    title = "{Lightest $0^{-+}$ Glueball as Dominant Constituent of $X(2370)$}",
    journal = {},
    eprint = "2607.20366",
    archivePrefix = "arXiv",
    primaryClass = "hep-ex",
    month = "7",
    year = "2026"
}

@article{BESIII:2026rzt,
    author = "Ablikim, Medina and others",
    collaboration = "BESIII",
    title = "{Observation of the $X(2370)$ in $J/\psi\rightarrow\gamma K^{0}_{S}K^{0}_{S}\pi^{0}$ and $J/\psi\rightarrow\gamma \pi^{0}\pi^{0}\eta$}",
    eprint = "2605.26495",
    archivePrefix = "arXiv",
    primaryClass = "hep-ex",
    doi = "10.1088/1674-1137/ae8acd",
    journal = "Chin. Phys. C",
    volume = "50",
    pages = "10",
    year = "2026"
}

@article{Brett:2019tzr,
    author = {Brett, Ruair\'\i{} and Bulava, John and Darvish, Daniel and Fallica, Jacob and Hanlon, Andrew and H\"orz, Ben and Morningstar, Colin},
    editor = "Meye, Curtis and Schumacher, Reinhard A.",
    title = "{Spectroscopy From The Lattice: The Scalar Glueball}",
    eprint = "1909.07306",
    archivePrefix = "arXiv",
    primaryClass = "hep-lat",
    doi = "10.1063/5.0008566",
    journal = "AIP Conf. Proc.",
    volume = "2249",
    number = "1",
    pages = "030032",
    year = "2020"
}

@article{Anisovich:2000ix,
    author = "Anisovich, A. V. and Baker, C. A. and Batty, C. J. and Bugg, D. V. and Nikonov, V. A. and Sarantsev, A. V. and Sarantsev, V. V. and Zou, B. S.",
    title = "{A study of anti-p p --{\ensuremath{>}} eta eta eta for masses 1960-MeV/c**2 to 2410-MeV/c**2}",
    doi = "10.1016/S0370-2693(00)01301-0",
    journal = "Phys. Lett. B",
    volume = "496",
    pages = "145--153",
    year = "2000"
}

@article{Zou:1998nr,
    author = "Zou, Bing-Song",
    editor = "Cicalo, C. and De Falco, A. and Puddu, Giovanna and Serci, S.",
    title = "{Search for glueballs from three-body annihilation of anti-p p inflight}",
    eprint = "hep-ex/9812007",
    archivePrefix = "arXiv",
    doi = "10.1016/S0375-9474(99)00178-5",
    journal = "Nucl. Phys. A",
    volume = "655",
    pages = "41--50",
    year = "1999"
}

@article{Ben:2026afy,
    author = "Ben, Di and Yang, Li-Ke and Zou, Bing-Song",
    title = "{On the Nature of $X(2370)$}",
    journal = {},
    eprint = "2609.01342",
    archivePrefix = "arXiv",
    primaryClass = "hep-ph",
    month = "9",
    year = "2026"
}

@article{Gui:2026adh,
    author = "Gui, Long-Cheng and Sun, Wei and Chen, Ying and Gong, Ming and Li, Geng and Liu, Zhaofeng",
    title = "{Scalar glueball-$s\bar{s}$ mixing in one flavor lattice QCD}",
    journal = {},
    eprint = "2607.17294",
    archivePrefix = "arXiv",
    primaryClass = "hep-lat",
    month = "7",
    year = "2026"
}

@article{Peardon:2009gh,
  author        = {Peardon, Michael and Bulava, John and Foley, Justin and Morningstar, Colin and Dudek, Jozef and Edwards, Robert G. and Joo, Balint and Lin, Huey-Wen and Richards, David G. and Juge, Keisuke Jimmy},
  collaboration = {Hadron Spectrum},
  title         = {{A Novel quark-field creation operator construction for hadronic physics in lattice QCD}},
  eprint        = {0905.2160},
  archiveprefix = {arXiv},
  primaryclass  = {hep-lat},
  reportnumber  = {JLAB-THY-09-985},
  doi           = {10.1103/PhysRevD.80.054506},
  journal       = {Phys. Rev. D},
  volume        = {80},
  pages         = {054506},
  year          = {2009}
}

@article{Edwards:2004sx,
  author        = {Edwards, Robert G. and Joo, Balint},
  editor        = {Bodwin, Geoffrey T. and Sinclair, D. K. and Eichten, E. and Holmgren, D. and Kronfeld, Andreas S. and Mackenzie, P. and Okamoto, M. and Simone, J. and El-Khadra, Aida X.},
  collaboration = {SciDAC, LHPC, UKQCD},
  title         = {{The Chroma software system for lattice QCD}},
  eprint        = {hep-lat/0409003},
  archiveprefix = {arXiv},
  reportnumber  = {JLAB-THY-04-54},
  doi           = {10.1016/j.nuclphysbps.2004.11.254},
  journal       = {Nucl. Phys. B Proc. Suppl.},
  volume        = {140},
  pages         = {832},
  year          = {2005}
}

@article{Clark:2009wm,
  author        = {Clark, M. A. and Babich, R. and Barros, K. and Brower, R. C. and Rebbi, C.},
  title         = {{Solving Lattice QCD systems of equations using mixed precision solvers on GPUs}},
  eprint        = {0911.3191},
  archiveprefix = {arXiv},
  primaryclass  = {hep-lat},
  doi           = {10.1016/j.cpc.2010.05.002},
  journal       = {Comput. Phys. Commun.},
  volume        = {181},
  pages         = {1517--1528},
  year          = {2010}
}

@inproceedings{Babich:2011np,
  author        = {Babich, R. and Clark, M. A. and Joo, B. and Shi, G. and Brower, R. C. and Gottlieb, S.},
  title         = {{Scaling Lattice QCD beyond 100 GPUs}},
  booktitle     = {{SC11 International Conference for High Performance Computing, Networking, Storage and Analysis}},
  eprint        = {1109.2935},
  archiveprefix = {arXiv},
  primaryclass  = {hep-lat},
  doi           = {10.1145/2063384.2063478},
  month         = {9},
  year          = {2011}
}

@misc{Jiang:2024lto,
      title={Use QUDA for lattice QCD calculation with Python}, 
      author={Xiangyu Jiang and Chunjiang Shi and Ying Chen and Ming Gong and Yi-Bo Yang},
      year={2024},
      eprint={2411.08461},
      archivePrefix={arXiv},
      primaryClass={hep-lat},
      url={https://arxiv.org/abs/2411.08461}, 
}

@article{Shi:2024fyv,
    author = "Shi, Chunjiang and Chen, Ying and Jiang, Xiangyu and Gong, Ming and Liu, Zhaofeng and Sun, Wei",
    title = "{Form factor for Dalitz decays from J/{\ensuremath{\psi}} to light pseudoscalars*}",
    eprint = "2403.11842",
    archivePrefix = "arXiv",
    primaryClass = "hep-lat",
    doi = "10.1088/1674-1137/ad641b",
    journal = "Chin. Phys. C",
    volume = "48",
    number = "11",
    pages = "113105",
    year = "2024"
}

@article{Hatton:2020qhk,
  author        = {Hatton, D. and Davies, C. T. H. and Galloway, B. and Koponen, J. and Lepage, G. P. and Lytle, A. T.},
  collaboration = {HPQCD},
  title         = {{Charmonium properties from lattice $QCD$+QED : Hyperfine splitting, $J/\psi$ leptonic width, charm quark mass, and $a^c_\mu$}},
  eprint        = {2005.01845},
  archiveprefix = {arXiv},
  primaryclass  = {hep-lat},
  doi           = {10.1103/PhysRevD.102.054511},
  journal       = {Phys. Rev. D},
  volume        = {102},
  number        = {5},
  pages         = {054511},
  year          = {2020}
}

@article{Dudek:2010wm,
    author = "Dudek, Jozef J. and Edwards, Robert G. and Peardon, Michael J. and Richards, David G. and Thomas, Christopher E.",
    title = "{Toward the excited meson spectrum of dynamical QCD}",
    eprint = "1004.4930",
    archivePrefix = "arXiv",
    primaryClass = "hep-ph",
    reportNumber = "JLAB-THY-10-1171",
    doi = "10.1103/PhysRevD.82.034508",
    journal = "Phys. Rev. D",
    volume = "82",
    pages = "034508",
    year = "2010"
}

@article{Dudek:2013yja,
    author = "Dudek, Jozef J. and Edwards, Robert G. and Guo, Peng and Thomas, Christopher E.",
    collaboration = "Hadron Spectrum",
    title = "{Toward the excited isoscalar meson spectrum from lattice QCD}",
    eprint = "1309.2608",
    archivePrefix = "arXiv",
    primaryClass = "hep-lat",
    reportNumber = "JLAB-THY-13-1786, TCDMATH-13-11",
    doi = "10.1103/PhysRevD.88.094505",
    journal = "Phys. Rev. D",
    volume = "88",
    number = "9",
    pages = "094505",
    year = "2013"
}

@article{Chen:2005qb,
    journal = {},
    author = "Chen, Yin and Liu, Da-qing and Liu, Yu-bin and Wu, Ji-min",
    title = "{Independent operators at different dimension}",
    eprint = "hep-lat/0512033",
    archivePrefix = "arXiv",
    month = "12",
    year = "2005"
}

@article{Zhu:2026zju,
    journal = {},
    author = "Zhu, Ruilin and Zhao, Qiang",
    title = "{Probing Glueball content of X(2370) through heavy quarkonium radiative decays and electron-positron annihilation}",
    eprint = "2608.23428",
    archivePrefix = "arXiv",
    primaryClass = "hep-ph",
    month = "8",
    year = "2026"
}

@article{Chen:2026lki,
    author = "Chen, Ying and Gui, Long-Cheng and Li, Geng and Sun, Wei",
    title = "{Production rate of glueball-like $X(2370)$ in $J/\psi$ radiative decay}",
    eprint = "2605.01757",
    archivePrefix = "arXiv",
    primaryClass = "hep-ph",
    doi = "10.1088/1674-1137/aeaa0f",
    journal = "Chin. Phys. C",
    volume = "51",
    pages = "011001",
    month = "5",
    year = "2027"
}

@article{Jiang:2022ffl,
    author = "Jiang, Xiangyu and Sun, Wei and Chen, Feiyu and Chen, Ying and Gong, Ming and Liu, Zhaofeng and Zhang, Renqiang",
    title = "{{\ensuremath{\eta}}-glueball mixing from Nf=2 lattice QCD}",
    eprint = "2205.12541",
    archivePrefix = "arXiv",
    primaryClass = "hep-lat",
    doi = "10.1103/PhysRevD.107.094510",
    journal = "Phys. Rev. D",
    volume = "107",
    number = "9",
    pages = "094510",
    year = "2023"
}

@article{Zhang:2026poz,
    journal = {},
    author = "Zhang, Sheng-Qi and Wan, Bing-Dong and Qiao, Cong-Feng",
    title = "{Decipher the nature of glueball candidate $X(2370)$}",
    eprint = "2609.05908",
    archivePrefix = "arXiv",
    primaryClass = "hep-ph",
    month = "9",
    year = "2026"
}

@article{Witten:1979vv,
    author = "Witten, Edward",
    title = "{Current Algebra Theorems for the U(1) Goldstone Boson}",
    reportNumber = "HUTP-79/A014",
    doi = "10.1016/0550-3213(79)90031-2",
    journal = "Nucl. Phys. B",
    volume = "156",
    pages = "269--283",
    year = "1979"
}

@article{Veneziano:1979ec,
  author       = {Veneziano, G.},
  title        = {{U(1) Without Instantons}},
  reportnumber = {CERN-TH-2651},
  doi          = {10.1016/0550-3213(79)90332-8},
  journal      = {Nucl. Phys. B},
  volume       = {159},
  pages        = {213--224},
  year         = {1979}
}

@article{NeilSitison2024,
    author = "Neil, Ethan T. and Sitison, Jacob W.",
    title = "Improved information criteria for Bayesian model averaging in lattice field theory",
    journal = "Phys. Rev. D",
    volume = "109",
    pages = "014510",
    year = "2024",
    doi = "10.1103/PhysRevD.109.014510",
    eprint = "2208.14983",
    archivePrefix = "arXiv",
    primaryClass = "stat.ME"
}

\clearpage
\allowdisplaybreaks[1]
\raggedbottom


\section*{Supplementary Materials}
\setcounter{equation}{0}
\setcounter{figure}{0}
\setcounter{table}{0}
\renewcommand{\theequation}{S\arabic{equation}}
\renewcommand{\thefigure}{S\arabic{figure}}
\renewcommand{\thetable}{S\arabic{table}}
\renewcommand{\theHequation}{supp.\arabic{equation}}
\renewcommand{\theHfigure}{supp.\arabic{figure}}
\renewcommand{\theHtable}{supp.\arabic{table}}
\section{S1. Wick contraction diagrams}
Here we show the Wick-contraction diagrams for the correlation matrix of the operator set
 \begin{eqnarray}\label{eq:supp-operator-set}
     \mathcal{S}&=&\{\mathcal{O}_\eta, \mathcal{O}_{\eta^*},\mathcal{O}_H, \mathcal{O}_{\phi\phi},\mathcal{O}_{f_0\eta},\mathcal{O}_{G_{0^+}\eta},\mathcal{O}_{G_{0^-}},\mathcal{O}_{3\eta}\}\nonumber\\
     &\equiv& \{\mathcal{O}_m,~m=0,1,\ldots,7\}.
 \end{eqnarray}
In each diagram, the solid lines with arrows stand for quark propagators, the spring loops indicate the glueball operators involved, and the separate parts are understood to be connected through implicit gluon lines. We retain all Wick contractions except those containing
a self-contracted quark loop at a single $\phi$
insertion, which are omitted under the Okubo–Zweig–Iizuka (OZI) rule.
In particular, quark-line-disconnected contractions
in which a quark loop connects two distinct $\phi$
insertions are retained. Including the disconnected contribution produces only a small change in the $\phi$ correlator.



\begingroup
\providecommand{\wickfigdir}{wick_appendix/figures}
\providecommand{\wickcaptionfile}{wick_appendix/caption.tex}

\long\def\wickcaption#1#2{\par\vspace{2mm}\begingroup
\ifdefined\wickmathcal\let\mathcal\wickmathcal\fi
\fontsize{9}{10.8}\selectfont\refstepcounter{figure}%
\noindent FIG.~\thefigure.\enspace #1#2\par\endgroup}

\makeatletter
\let\wickrestoregrid\relax
\ifdefined\onecolumngrid
  \ifnum\pagegrid@col>1\relax
    \let\wickrestoregrid\twocolumngrid
    \onecolumngrid
  \fi
\else
  \if@twocolumn
    \let\wickrestoregrid\twocolumn
    \onecolumn
  \fi
\fi
\makeatother
\long\def\wickCaptionGlue{Wick-contraction topologies with a $G_{0^-}$ source. Operator names are marked at each insertion; $\eta/\eta^\star/H$ denotes the alternatives $\eta$, $\eta^\star$, or $H$. The left and right endpoints are the source and sink, respectively. Source labels specify the operators before Hermitian conjugation; dagger symbols are suppressed. Curly closed loops denote gluonic operators; gray ovals denote quark-bilinear insertions. Arrows indicate quark-flow direction, and unmarked crossings are not vertices. At the $\phi\phi$ endpoint, the two insertions are $\phi_{\mathbf q}$ and $\phi_{-\mathbf q}$, with zero total momentum. Polarization indices are suppressed. Projection factors, coefficients and vacuum subtraction are not shown.}

\long\def\wickCaptionEta{Wick-contraction topologies with an $\eta$, $\eta^\star$, or $H$ source. The first block represents their mutual correlations, with one independent operator choice at each endpoint; only the upper triangle is shown. Channels with a $G_{0^-}$ endpoint have already been shown. For a $\phi\phi$ endpoint, single-insertion $\phi$ loops are excluded, while loops joining its two insertions are retained. Diagram conventions follow Fig.~\ref{fig:wick-glue}. Below a representative diagram, $\mathcal{P}_{\mathrm{src}}[N]$, $\mathcal{P}_{\mathrm{snk}}[N]$, or $\mathcal{P}_{\mathrm{src,snk}}[N]$ denotes the distinct contractions obtained by interchanging the two complete bilinear insertions at the source, sink, or independently at both ends. Their Dirac structures, momenta and implicit polarization assignments move together. $N$ counts distinct trace structures, including the displayed representative, after cyclic trace rotations and reordering trace factors; it is not a multiplicative factor. Unmarked diagrams have no additional assignments of this type. Source--sink interchange is not included.}

\long\def\wickCaptionPhiPhi{Wick-contraction topologies with a $\phi\phi$ source and the remaining sinks. Single-insertion $\phi$ loops are excluded at every $\phi\phi$ endpoint; loops joining its two $\phi$ insertions are retained. The source insertions are $\phi_{\mathbf p}$ and $\phi_{-\mathbf p}$; a $\phi\phi$ sink contains $\phi_{\mathbf q}$ and $\phi_{-\mathbf q}$. Each pair has zero total momentum, with independent source and sink momentum projections. The individual momenta lie on the first nonzero shell. Polarization indices are suppressed; the transverse polarizations and six-term projection at each end are understood. The $\mathcal{P}$ markers include the distinct assignments of these insertions. Diagram conventions follow Fig.~\ref{fig:wick-glue}; permutation notation is defined in Fig.~\ref{fig:wick-eta}.}

\long\def\wickCaptionFzeroEta{Wick-contraction topologies with an $f_0\eta$ source and the remaining sinks. Annihilation and disconnected sectors are retained. The $\mathcal{P}$ markers include the distinct $f_0/\eta$ assignments at the indicated ends; their contributions need not be equal. Diagram conventions follow Fig.~\ref{fig:wick-glue}; permutation notation is defined in Fig.~\ref{fig:wick-eta}.}

\long\def\wickCaptionGplusEta{Wick-contraction topologies with a $G_{0^+}\eta$ source and the remaining sinks. The curly loop at each composite endpoint denotes its explicit $G_{0^+}$ factor. Gauge-field correlations are implicit. Diagram conventions follow Fig.~\ref{fig:wick-glue}.}

\long\def\wickCaptionThreeEta{Wick-contraction topologies for $3\eta$ with itself. All 38 directed topologies are retained, including partially and fully annihilating sectors. Identical $\eta$ factors and cyclic trace rotations are combined; reversed traces are not identified. Diagram conventions follow Fig.~\ref{fig:wick-glue}.}

\makeatletter
\@ifundefined{c@wicklayouttable}{\newcounter{wicklayouttable}}{}
\let\c@table\c@wicklayouttable
\def\theHtable{wicklayout.\arabic{wicklayouttable}}
\makeatother

\setlength{\fboxrule}{0.45pt}
\setlength{\fboxsep}{2.2mm}
\setlength{\arrayrulewidth}{0.45pt}
\setlength{\tabcolsep}{2.2mm}
\setlength{\LTleft}{0pt}
\setlength{\LTright}{\fill}
\setlength{\LTpre}{0pt}
\setlength{\LTpost}{0pt}
\newlength{\wickcellwidth}
\newlength{\wickslotwidth}
\newsavebox{\wickartbox}
\long\def\wickfitart#1{\sbox{\wickartbox}{#1}%
\ifdim\wd\wickartbox>\linewidth
\resizebox{\linewidth}{!}{\usebox{\wickartbox}}%
\else\usebox{\wickartbox}\fi}
\setlength{\parindent}{0pt}
\setlength{\parskip}{0pt}
\raggedbottom
\makeatletter
\def\wickgroupstart{\par\begingroup
\ifdim\pagegoal<\maxdimen
  \dimen@=\pagegoal\advance\dimen@ by -\pagetotal
  \ifdim\dimen@<50mm\newpage\fi
\fi
\endgroup\addvspace{5mm}}
\makeatother
\par\vspace*{6mm}
\wickgroupstart
{\fontsize{11}{13}\selectfont $G_{0^-}$}\par\nopagebreak[4]\vskip 2.5mm
\setlength{\wickslotwidth}{\dimexpr(\linewidth-10mm)/3\relax}
\noindent\hbox to \linewidth{%
\fbox{\begin{minipage}[t]{\dimexpr1\wickslotwidth+0mm-2\fboxsep-2\fboxrule\relax}
{\small\strut $\langle O_{G_{0^-}}\,O_{G_{0^-}}\rangle$}\par\vskip 1.7mm
\setlength{\wickcellwidth}{\dimexpr(\linewidth-0mm)/1\relax}
\hbox to \linewidth{%
\begin{minipage}[c][23.0000mm][c]{\wickcellwidth}\centering
\wickfitart{\includegraphics[page=1,trim=2mm 2mm 2mm 2mm,clip]{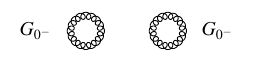}}
\end{minipage}%
\hfil}
\end{minipage}}%
\hspace{5mm}%
\fbox{\begin{minipage}[t]{\dimexpr1\wickslotwidth+0mm-2\fboxsep-2\fboxrule\relax}
{\small\strut $\langle O_{G_{0^-}}\,O_{\eta/\eta^\star/H}\rangle$}\par\vskip 1.7mm
\setlength{\wickcellwidth}{\dimexpr(\linewidth-0mm)/1\relax}
\hbox to \linewidth{%
\begin{minipage}[c][23.0000mm][c]{\wickcellwidth}\centering
\wickfitart{\includegraphics[page=2,trim=2mm 2mm 2mm 2mm,clip]{wick_appendix/figures/wick_panels.pdf}}
\end{minipage}%
\hfil}
\end{minipage}}%
\hspace{5mm}%
\fbox{\begin{minipage}[t]{\dimexpr1\wickslotwidth+0mm-2\fboxsep-2\fboxrule\relax}
{\small\strut $\langle O_{G_{0^-}}\,O_{\phi\phi}\rangle$}\par\vskip 1.7mm
\setlength{\wickcellwidth}{\dimexpr(\linewidth-0mm)/1\relax}
\hbox to \linewidth{%
\begin{minipage}[c][23.0000mm][c]{\wickcellwidth}\centering
\wickfitart{\includegraphics[page=3,trim=2mm 2mm 2mm 2mm,clip]{wick_appendix/figures/wick_panels.pdf}}
\end{minipage}%
\hfil}
\end{minipage}}%
\hfil}\par\vskip 3mm\penalty0
\setlength{\wickslotwidth}{\dimexpr(\linewidth-10mm)/3\relax}
\noindent\hbox to \linewidth{%
\fbox{\begin{minipage}[t]{\dimexpr2\wickslotwidth+5mm-2\fboxsep-2\fboxrule\relax}
{\small\strut $\langle O_{G_{0^-}}\,O_{f_0\eta}\rangle$}\par\vskip 1.7mm
\setlength{\wickcellwidth}{\dimexpr(\linewidth-5mm)/2\relax}
\hbox to \linewidth{%
\begin{minipage}[c][24.0000mm][c]{\wickcellwidth}\centering
\wickfitart{\includegraphics[page=4,trim=2mm 2mm 2mm 2mm,clip]{wick_appendix/figures/wick_panels.pdf}}
\end{minipage}%
\hspace{5mm}%
\begin{minipage}[c][24.0000mm][c]{\wickcellwidth}\centering
\wickfitart{\includegraphics[page=5,trim=2mm 2mm 2mm 2mm,clip]{wick_appendix/figures/wick_panels.pdf}}
\end{minipage}%
\hfil}
\end{minipage}}%
\hspace{5mm}%
\fbox{\begin{minipage}[t]{\dimexpr1\wickslotwidth+0mm-2\fboxsep-2\fboxrule\relax}
{\small\strut $\langle O_{G_{0^-}}\,O_{G_{0^+}\eta}\rangle$}\par\vskip 1.7mm
\setlength{\wickcellwidth}{\dimexpr(\linewidth-0mm)/1\relax}
\hbox to \linewidth{%
\begin{minipage}[c][24.0000mm][c]{\wickcellwidth}\centering
\wickfitart{\includegraphics[page=6,trim=2mm 2mm 2mm 2mm,clip]{wick_appendix/figures/wick_panels.pdf}}
\end{minipage}%
\hfil}
\end{minipage}}%
\hfil}\par\vskip 3mm\penalty0
\setlength{\wickslotwidth}{\dimexpr(\linewidth-10mm)/3\relax}
\noindent\hbox to \linewidth{%
\fbox{\begin{minipage}[t]{\dimexpr3\wickslotwidth+10mm-2\fboxsep-2\fboxrule\relax}
{\small\strut $\langle O_{G_{0^-}}\,O_{3\eta}\rangle$}\par\vskip 1.7mm
\setlength{\wickcellwidth}{\dimexpr(\linewidth-10mm)/3\relax}
\hbox to \linewidth{%
\begin{minipage}[c][29.0000mm][c]{\wickcellwidth}\centering
\wickfitart{\includegraphics[page=7,trim=2mm 2mm 2mm 2mm,clip]{wick_appendix/figures/wick_panels.pdf}}
\end{minipage}%
\hspace{5mm}%
\begin{minipage}[c][29.0000mm][c]{\wickcellwidth}\centering
\wickfitart{\includegraphics[page=8,trim=2mm 2mm 2mm 2mm,clip]{wick_appendix/figures/wick_panels.pdf}}
\end{minipage}%
\hspace{5mm}%
\begin{minipage}[c][29.0000mm][c]{\wickcellwidth}\centering
\wickfitart{\includegraphics[page=9,trim=2mm 2mm 2mm 2mm,clip]{wick_appendix/figures/wick_panels.pdf}}
\end{minipage}%
\hfil}
\end{minipage}}%
\hfil}\par\vskip 3mm\penalty0
\par\nopagebreak[4]\begin{minipage}{\linewidth}
\wickcaption{\wickCaptionGlue}{\label{fig:wick-glue}\label{fig:wick-all}}
\end{minipage}\par\vskip 3mm\penalty0
\wickgroupstart
{\fontsize{11}{13}\selectfont $\eta/\eta^\star/H$}\par\nopagebreak[4]\vskip 2.5mm
\setlength{\wickslotwidth}{\dimexpr(\linewidth-10mm)/3\relax}
\noindent\hbox to \linewidth{%
\fbox{\begin{minipage}[t]{\dimexpr3\wickslotwidth+10mm-2\fboxsep-2\fboxrule\relax}
{\small\strut $\langle O_{\eta/\eta^\star/H}\,O_{\eta/\eta^\star/H}\rangle$}\par\vskip 1.7mm
\setlength{\wickcellwidth}{\dimexpr(\linewidth-5mm)/2\relax}
\hbox to \linewidth{%
\begin{minipage}[c][23.0000mm][c]{\wickcellwidth}\centering
\wickfitart{\includegraphics[page=10,trim=2mm 2mm 2mm 2mm,clip]{wick_appendix/figures/wick_panels.pdf}}
\end{minipage}%
\hspace{5mm}%
\begin{minipage}[c][23.0000mm][c]{\wickcellwidth}\centering
\wickfitart{\includegraphics[page=11,trim=2mm 2mm 2mm 2mm,clip]{wick_appendix/figures/wick_panels.pdf}}
\end{minipage}%
\hfil}
\end{minipage}}%
\hfil}\par\vskip 3mm\penalty0
\setlength{\wickslotwidth}{\dimexpr(\linewidth-10mm)/3\relax}
\noindent\hbox to \linewidth{%
\fbox{\begin{minipage}[t]{\dimexpr3\wickslotwidth+10mm-2\fboxsep-2\fboxrule\relax}
{\small\strut $\langle O_{\eta/\eta^\star/H}\,O_{\phi\phi}\rangle$}\par\vskip 1.7mm
\setlength{\wickcellwidth}{\dimexpr(\linewidth-5mm)/2\relax}
\hbox to \linewidth{%
\begin{minipage}[c][28.5000mm][c]{\wickcellwidth}\centering
\wickfitart{\includegraphics[page=12,trim=2mm 2mm 2mm 2mm,clip]{wick_appendix/figures/wick_panels.pdf}}
\end{minipage}%
\hspace{5mm}%
\begin{minipage}[c][28.5000mm][c]{\wickcellwidth}\centering
\wickfitart{\includegraphics[page=13,trim=2mm 2mm 2mm 2mm,clip]{wick_appendix/figures/wick_panels.pdf}}
\end{minipage}%
\hfil}
\end{minipage}}%
\hfil}\par\vskip 3mm\penalty0
\begin{longtable}{@{}|p{\dimexpr\linewidth-2\tabcolsep-2\arrayrulewidth\relax}|@{}}
\hline
\rule{0pt}{4.7mm}{\small $\langle O_{\eta/\eta^\star/H}\,O_{f_0\eta}\rangle$}\\*[1.7mm]
\endfirsthead
\hline
\rule{0pt}{4.7mm}{\small $\langle O_{\eta/\eta^\star/H}\,O_{f_0\eta}\rangle$\quad(continued)}\\*[1.7mm]
\endhead
\hline\endfoot
\hline\endlastfoot
\begin{minipage}{\linewidth}
\setlength{\wickcellwidth}{\dimexpr(\linewidth-5mm)/2\relax}
\hbox to \linewidth{%
\begin{minipage}[c][28.5000mm][c]{\wickcellwidth}\centering
\wickfitart{\includegraphics[page=14,trim=2mm 2mm 2mm 2mm,clip]{wick_appendix/figures/wick_panels.pdf}}
\end{minipage}%
\hspace{5mm}%
\begin{minipage}[c][28.5000mm][c]{\wickcellwidth}\centering
\wickfitart{\includegraphics[page=15,trim=2mm 2mm 2mm 2mm,clip]{wick_appendix/figures/wick_panels.pdf}}
\end{minipage}%
\hfil}
\end{minipage}\\[2.0mm]
\begin{minipage}{\linewidth}
\setlength{\wickcellwidth}{\dimexpr(\linewidth-5mm)/2\relax}
\hbox to \linewidth{%
\begin{minipage}[c][24.0000mm][c]{\wickcellwidth}\centering
\wickfitart{\includegraphics[page=16,trim=2mm 2mm 2mm 2mm,clip]{wick_appendix/figures/wick_panels.pdf}}
\end{minipage}%
\hspace{5mm}%
\begin{minipage}[c][24.0000mm][c]{\wickcellwidth}\centering
\wickfitart{\includegraphics[page=17,trim=2mm 2mm 2mm 2mm,clip]{wick_appendix/figures/wick_panels.pdf}}
\end{minipage}%
\hfil}
\end{minipage}\\[2.0mm]
\end{longtable}
\par\vskip 3mm\penalty0
\setlength{\wickslotwidth}{\dimexpr(\linewidth-10mm)/3\relax}
\noindent\hbox to \linewidth{%
\fbox{\begin{minipage}[t]{\dimexpr3\wickslotwidth+10mm-2\fboxsep-2\fboxrule\relax}
{\small\strut $\langle O_{\eta/\eta^\star/H}\,O_{G_{0^+}\eta}\rangle$}\par\vskip 1.7mm
\setlength{\wickcellwidth}{\dimexpr(\linewidth-5mm)/2\relax}
\hbox to \linewidth{%
\begin{minipage}[c][23.0000mm][c]{\wickcellwidth}\centering
\wickfitart{\includegraphics[page=18,trim=2mm 2mm 2mm 2mm,clip]{wick_appendix/figures/wick_panels.pdf}}
\end{minipage}%
\hspace{5mm}%
\begin{minipage}[c][23.0000mm][c]{\wickcellwidth}\centering
\wickfitart{\includegraphics[page=19,trim=2mm 2mm 2mm 2mm,clip]{wick_appendix/figures/wick_panels.pdf}}
\end{minipage}%
\hfil}
\end{minipage}}%
\hfil}\par\vskip 3mm\penalty0
\begin{longtable}{@{}|p{\dimexpr\linewidth-2\tabcolsep-2\arrayrulewidth\relax}|@{}}
\hline
\rule{0pt}{4.7mm}{\small $\langle O_{\eta/\eta^\star/H}\,O_{3\eta}\rangle$}\\*[1.7mm]
\endfirsthead
\hline
\rule{0pt}{4.7mm}{\small $\langle O_{\eta/\eta^\star/H}\,O_{3\eta}\rangle$\quad(continued)}\\*[1.7mm]
\endhead
\hline\endfoot
\endlastfoot
\begin{minipage}{\linewidth}
\setlength{\wickcellwidth}{\dimexpr(\linewidth-10mm)/3\relax}
\hbox to \linewidth{%
\begin{minipage}[c][29.0000mm][c]{\wickcellwidth}\centering
\wickfitart{\includegraphics[page=20,trim=2mm 2mm 2mm 2mm,clip]{wick_appendix/figures/wick_panels.pdf}}
\end{minipage}%
\hspace{5mm}%
\begin{minipage}[c][29.0000mm][c]{\wickcellwidth}\centering
\wickfitart{\includegraphics[page=21,trim=2mm 2mm 2mm 2mm,clip]{wick_appendix/figures/wick_panels.pdf}}
\end{minipage}%
\hspace{5mm}%
\begin{minipage}[c][29.0000mm][c]{\wickcellwidth}\centering
\wickfitart{\includegraphics[page=22,trim=2mm 2mm 2mm 2mm,clip]{wick_appendix/figures/wick_panels.pdf}}
\end{minipage}%
\hfil}
\end{minipage}\\[2.0mm]
\begin{minipage}{\linewidth}
\setlength{\wickcellwidth}{\dimexpr(\linewidth-10mm)/3\relax}
\hbox to \linewidth{%
\begin{minipage}[c][29.0000mm][c]{\wickcellwidth}\centering
\wickfitart{\includegraphics[page=23,trim=2mm 2mm 2mm 2mm,clip]{wick_appendix/figures/wick_panels.pdf}}
\end{minipage}%
\hspace{5mm}%
\begin{minipage}[c][29.0000mm][c]{\wickcellwidth}\centering
\wickfitart{\includegraphics[page=24,trim=2mm 2mm 2mm 2mm,clip]{wick_appendix/figures/wick_panels.pdf}}
\end{minipage}%
\hspace{5mm}%
\begin{minipage}[c][29.0000mm][c]{\wickcellwidth}\centering
\wickfitart{\includegraphics[page=25,trim=2mm 2mm 2mm 2mm,clip]{wick_appendix/figures/wick_panels.pdf}}
\end{minipage}%
\hfil}
\end{minipage}\\[2.0mm]
\begin{minipage}{\linewidth}
\setlength{\wickcellwidth}{\dimexpr(\linewidth-10mm)/3\relax}
\hbox to \linewidth{%
\begin{minipage}[c][27.0000mm][c]{\wickcellwidth}\centering
\wickfitart{\includegraphics[page=26,trim=2mm 2mm 2mm 2mm,clip]{wick_appendix/figures/wick_panels.pdf}}
\end{minipage}%
\hfil}
\end{minipage}\\*
\noalign{\nobreak\hrule height\arrayrulewidth\nobreak}
\multicolumn{1}{@{}p{\linewidth}@{}}{%
\begin{minipage}{\linewidth}
\wickcaption{\wickCaptionEta}{\label{fig:wick-eta}}
\end{minipage}}\\
\end{longtable}
\par\vskip 3mm\penalty0
\wickgroupstart
{\fontsize{11}{13}\selectfont $\phi\phi$}\par\nopagebreak[4]\vskip 2.5mm
\begin{longtable}{@{}|p{\dimexpr\linewidth-2\tabcolsep-2\arrayrulewidth\relax}|@{}}
\hline
\rule{0pt}{4.7mm}{\small $\langle O_{\phi\phi}\,O_{\phi\phi}\rangle$}\\*[1.7mm]
\endfirsthead
\hline
\rule{0pt}{4.7mm}{\small $\langle O_{\phi\phi}\,O_{\phi\phi}\rangle$\quad(continued)}\\*[1.7mm]
\endhead
\hline\endfoot
\hline\endlastfoot
\begin{minipage}{\linewidth}
\setlength{\wickcellwidth}{\dimexpr(\linewidth-10mm)/3\relax}
\hbox to \linewidth{%
\begin{minipage}[c][29.5000mm][c]{\wickcellwidth}\centering
\wickfitart{\includegraphics[page=27,trim=2mm 2mm 2mm 2mm,clip]{wick_appendix/figures/wick_panels.pdf}}
\end{minipage}%
\hspace{5mm}%
\begin{minipage}[c][29.5000mm][c]{\wickcellwidth}\centering
\wickfitart{\includegraphics[page=28,trim=2mm 2mm 2mm 2mm,clip]{wick_appendix/figures/wick_panels.pdf}}
\end{minipage}%
\hspace{5mm}%
\begin{minipage}[c][29.5000mm][c]{\wickcellwidth}\centering
\wickfitart{\includegraphics[page=29,trim=2mm 2mm 2mm 2mm,clip]{wick_appendix/figures/wick_panels.pdf}}
\end{minipage}%
\hfil}
\end{minipage}\\[2.0mm]
\begin{minipage}{\linewidth}
\setlength{\wickcellwidth}{\dimexpr(\linewidth-10mm)/3\relax}
\hbox to \linewidth{%
\begin{minipage}[c][23.0000mm][c]{\wickcellwidth}\centering
\wickfitart{\includegraphics[page=30,trim=2mm 2mm 2mm 2mm,clip]{wick_appendix/figures/wick_panels.pdf}}
\end{minipage}%
\hfil}
\end{minipage}\\[2.0mm]
\end{longtable}
\par\vskip 3mm\penalty0
\begin{longtable}{@{}|p{\dimexpr\linewidth-2\tabcolsep-2\arrayrulewidth\relax}|@{}}
\hline
\rule{0pt}{4.7mm}{\small $\langle O_{\phi\phi}\,O_{f_0\eta}\rangle$}\\*[1.7mm]
\endfirsthead
\hline
\rule{0pt}{4.7mm}{\small $\langle O_{\phi\phi}\,O_{f_0\eta}\rangle$\quad(continued)}\\*[1.7mm]
\endhead
\hline\endfoot
\hline\endlastfoot
\begin{minipage}{\linewidth}
\setlength{\wickcellwidth}{\dimexpr(\linewidth-10mm)/3\relax}
\hbox to \linewidth{%
\begin{minipage}[c][29.5000mm][c]{\wickcellwidth}\centering
\wickfitart{\includegraphics[page=31,trim=2mm 2mm 2mm 2mm,clip]{wick_appendix/figures/wick_panels.pdf}}
\end{minipage}%
\hspace{5mm}%
\begin{minipage}[c][29.5000mm][c]{\wickcellwidth}\centering
\wickfitart{\includegraphics[page=32,trim=2mm 2mm 2mm 2mm,clip]{wick_appendix/figures/wick_panels.pdf}}
\end{minipage}%
\hspace{5mm}%
\begin{minipage}[c][29.5000mm][c]{\wickcellwidth}\centering
\wickfitart{\includegraphics[page=33,trim=2mm 2mm 2mm 2mm,clip]{wick_appendix/figures/wick_panels.pdf}}
\end{minipage}%
\hfil}
\end{minipage}\\[2.0mm]
\begin{minipage}{\linewidth}
\setlength{\wickcellwidth}{\dimexpr(\linewidth-10mm)/3\relax}
\hbox to \linewidth{%
\begin{minipage}[c][28.5000mm][c]{\wickcellwidth}\centering
\wickfitart{\includegraphics[page=34,trim=2mm 2mm 2mm 2mm,clip]{wick_appendix/figures/wick_panels.pdf}}
\end{minipage}%
\hspace{5mm}%
\begin{minipage}[c][28.5000mm][c]{\wickcellwidth}\centering
\wickfitart{\includegraphics[page=35,trim=2mm 2mm 2mm 2mm,clip]{wick_appendix/figures/wick_panels.pdf}}
\end{minipage}%
\hspace{5mm}%
\begin{minipage}[c][28.5000mm][c]{\wickcellwidth}\centering
\wickfitart{\includegraphics[page=36,trim=2mm 2mm 2mm 2mm,clip]{wick_appendix/figures/wick_panels.pdf}}
\end{minipage}%
\hfil}
\end{minipage}\\[2.0mm]
\end{longtable}
\par\vskip 3mm\penalty0
\setlength{\wickslotwidth}{\dimexpr(\linewidth-10mm)/3\relax}
\noindent\hbox to \linewidth{%
\fbox{\begin{minipage}[t]{\dimexpr2\wickslotwidth+5mm-2\fboxsep-2\fboxrule\relax}
{\small\strut $\langle O_{\phi\phi}\,O_{G_{0^+}\eta}\rangle$}\par\vskip 1.7mm
\setlength{\wickcellwidth}{\dimexpr(\linewidth-5mm)/2\relax}
\hbox to \linewidth{%
\begin{minipage}[c][28.5000mm][c]{\wickcellwidth}\centering
\wickfitart{\includegraphics[page=37,trim=2mm 2mm 2mm 2mm,clip]{wick_appendix/figures/wick_panels.pdf}}
\end{minipage}%
\hspace{5mm}%
\begin{minipage}[c][28.5000mm][c]{\wickcellwidth}\centering
\wickfitart{\includegraphics[page=38,trim=2mm 2mm 2mm 2mm,clip]{wick_appendix/figures/wick_panels.pdf}}
\end{minipage}%
\hfil}
\end{minipage}}%
\hfil}\par\vskip 3mm\penalty0
\begin{longtable}{@{}|p{\dimexpr\linewidth-2\tabcolsep-2\arrayrulewidth\relax}|@{}}
\hline
\rule{0pt}{4.7mm}{\small $\langle O_{\phi\phi}\,O_{3\eta}\rangle$}\\*[1.7mm]
\endfirsthead
\hline
\rule{0pt}{4.7mm}{\small $\langle O_{\phi\phi}\,O_{3\eta}\rangle$\quad(continued)}\\*[1.7mm]
\endhead
\hline\endfoot
\endlastfoot
\begin{minipage}{\linewidth}
\setlength{\wickcellwidth}{\dimexpr(\linewidth-10mm)/3\relax}
\hbox to \linewidth{%
\begin{minipage}[c][28.5000mm][c]{\wickcellwidth}\centering
\wickfitart{\includegraphics[page=39,trim=2mm 2mm 2mm 2mm,clip]{wick_appendix/figures/wick_panels.pdf}}
\end{minipage}%
\hspace{5mm}%
\begin{minipage}[c][28.5000mm][c]{\wickcellwidth}\centering
\wickfitart{\includegraphics[page=40,trim=2mm 2mm 2mm 2mm,clip]{wick_appendix/figures/wick_panels.pdf}}
\end{minipage}%
\hspace{5mm}%
\begin{minipage}[c][28.5000mm][c]{\wickcellwidth}\centering
\wickfitart{\includegraphics[page=41,trim=2mm 2mm 2mm 2mm,clip]{wick_appendix/figures/wick_panels.pdf}}
\end{minipage}%
\hfil}
\end{minipage}\\[2.0mm]
\begin{minipage}{\linewidth}
\setlength{\wickcellwidth}{\dimexpr(\linewidth-10mm)/3\relax}
\hbox to \linewidth{%
\begin{minipage}[c][34.5000mm][c]{\wickcellwidth}\centering
\wickfitart{\includegraphics[page=42,trim=2mm 2mm 2mm 2mm,clip]{wick_appendix/figures/wick_panels.pdf}}
\end{minipage}%
\hspace{5mm}%
\begin{minipage}[c][34.5000mm][c]{\wickcellwidth}\centering
\wickfitart{\includegraphics[page=43,trim=2mm 2mm 2mm 2mm,clip]{wick_appendix/figures/wick_panels.pdf}}
\end{minipage}%
\hspace{5mm}%
\begin{minipage}[c][34.5000mm][c]{\wickcellwidth}\centering
\wickfitart{\includegraphics[page=44,trim=2mm 2mm 2mm 2mm,clip]{wick_appendix/figures/wick_panels.pdf}}
\end{minipage}%
\hfil}
\end{minipage}\\[2.0mm]
\begin{minipage}{\linewidth}
\setlength{\wickcellwidth}{\dimexpr(\linewidth-10mm)/3\relax}
\hbox to \linewidth{%
\begin{minipage}[c][32.5000mm][c]{\wickcellwidth}\centering
\wickfitart{\includegraphics[page=45,trim=2mm 2mm 2mm 2mm,clip]{wick_appendix/figures/wick_panels.pdf}}
\end{minipage}%
\hspace{5mm}%
\begin{minipage}[c][32.5000mm][c]{\wickcellwidth}\centering
\wickfitart{\includegraphics[page=46,trim=2mm 2mm 2mm 2mm,clip]{wick_appendix/figures/wick_panels.pdf}}
\end{minipage}%
\hspace{5mm}%
\begin{minipage}[c][32.5000mm][c]{\wickcellwidth}\centering
\wickfitart{\includegraphics[page=47,trim=2mm 2mm 2mm 2mm,clip]{wick_appendix/figures/wick_panels.pdf}}
\end{minipage}%
\hfil}
\end{minipage}\\[2.0mm]
\begin{minipage}{\linewidth}
\setlength{\wickcellwidth}{\dimexpr(\linewidth-10mm)/3\relax}
\hbox to \linewidth{%
\begin{minipage}[c][28.0000mm][c]{\wickcellwidth}\centering
\wickfitart{\includegraphics[page=48,trim=2mm 2mm 2mm 2mm,clip]{wick_appendix/figures/wick_panels.pdf}}
\end{minipage}%
\hspace{5mm}%
\begin{minipage}[c][28.0000mm][c]{\wickcellwidth}\centering
\wickfitart{\includegraphics[page=49,trim=2mm 2mm 2mm 2mm,clip]{wick_appendix/figures/wick_panels.pdf}}
\end{minipage}%
\hfil}
\end{minipage}\\*
\noalign{\nobreak\hrule height\arrayrulewidth\nobreak}
\multicolumn{1}{@{}p{\linewidth}@{}}{%
\begin{minipage}{\linewidth}
\wickcaption{\wickCaptionPhiPhi}{\label{fig:wick-phiphi}}
\end{minipage}}\\
\end{longtable}
\par\vskip 3mm\penalty0
\wickgroupstart
{\fontsize{11}{13}\selectfont $f_0\eta$}\par\nopagebreak[4]\vskip 2.5mm
\begin{longtable}{@{}|p{\dimexpr\linewidth-2\tabcolsep-2\arrayrulewidth\relax}|@{}}
\hline
\rule{0pt}{4.7mm}{\small $\langle O_{f_0\eta}\,O_{f_0\eta}\rangle$}\\*[1.7mm]
\endfirsthead
\hline
\rule{0pt}{4.7mm}{\small $\langle O_{f_0\eta}\,O_{f_0\eta}\rangle$\quad(continued)}\\*[1.7mm]
\endhead
\hline\endfoot
\hline\endlastfoot
\begin{minipage}{\linewidth}
\setlength{\wickcellwidth}{\dimexpr(\linewidth-10mm)/3\relax}
\hbox to \linewidth{%
\begin{minipage}[c][29.5000mm][c]{\wickcellwidth}\centering
\wickfitart{\includegraphics[page=50,trim=2mm 2mm 2mm 2mm,clip]{wick_appendix/figures/wick_panels.pdf}}
\end{minipage}%
\hspace{5mm}%
\begin{minipage}[c][29.5000mm][c]{\wickcellwidth}\centering
\wickfitart{\includegraphics[page=51,trim=2mm 2mm 2mm 2mm,clip]{wick_appendix/figures/wick_panels.pdf}}
\end{minipage}%
\hspace{5mm}%
\begin{minipage}[c][29.5000mm][c]{\wickcellwidth}\centering
\wickfitart{\includegraphics[page=52,trim=2mm 2mm 2mm 2mm,clip]{wick_appendix/figures/wick_panels.pdf}}
\end{minipage}%
\hfil}
\end{minipage}\\[2.0mm]
\begin{minipage}{\linewidth}
\setlength{\wickcellwidth}{\dimexpr(\linewidth-10mm)/3\relax}
\hbox to \linewidth{%
\begin{minipage}[c][29.5000mm][c]{\wickcellwidth}\centering
\wickfitart{\includegraphics[page=53,trim=2mm 2mm 2mm 2mm,clip]{wick_appendix/figures/wick_panels.pdf}}
\end{minipage}%
\hspace{5mm}%
\begin{minipage}[c][29.5000mm][c]{\wickcellwidth}\centering
\wickfitart{\includegraphics[page=54,trim=2mm 2mm 2mm 2mm,clip]{wick_appendix/figures/wick_panels.pdf}}
\end{minipage}%
\hspace{5mm}%
\begin{minipage}[c][29.5000mm][c]{\wickcellwidth}\centering
\wickfitart{\includegraphics[page=55,trim=2mm 2mm 2mm 2mm,clip]{wick_appendix/figures/wick_panels.pdf}}
\end{minipage}%
\hfil}
\end{minipage}\\[2.0mm]
\begin{minipage}{\linewidth}
\setlength{\wickcellwidth}{\dimexpr(\linewidth-10mm)/3\relax}
\hbox to \linewidth{%
\begin{minipage}[c][24.0000mm][c]{\wickcellwidth}\centering
\wickfitart{\includegraphics[page=56,trim=2mm 2mm 2mm 2mm,clip]{wick_appendix/figures/wick_panels.pdf}}
\end{minipage}%
\hspace{5mm}%
\begin{minipage}[c][24.0000mm][c]{\wickcellwidth}\centering
\wickfitart{\includegraphics[page=57,trim=2mm 2mm 2mm 2mm,clip]{wick_appendix/figures/wick_panels.pdf}}
\end{minipage}%
\hspace{5mm}%
\begin{minipage}[c][24.0000mm][c]{\wickcellwidth}\centering
\wickfitart{\includegraphics[page=58,trim=2mm 2mm 2mm 2mm,clip]{wick_appendix/figures/wick_panels.pdf}}
\end{minipage}%
\hfil}
\end{minipage}\\[2.0mm]
\begin{minipage}{\linewidth}
\setlength{\wickcellwidth}{\dimexpr(\linewidth-10mm)/3\relax}
\hbox to \linewidth{%
\begin{minipage}[c][23.0000mm][c]{\wickcellwidth}\centering
\wickfitart{\includegraphics[page=59,trim=2mm 2mm 2mm 2mm,clip]{wick_appendix/figures/wick_panels.pdf}}
\end{minipage}%
\hfil}
\end{minipage}\\[2.0mm]
\end{longtable}
\par\vskip 3mm\penalty0
\begin{longtable}{@{}|p{\dimexpr\linewidth-2\tabcolsep-2\arrayrulewidth\relax}|@{}}
\hline
\rule{0pt}{4.7mm}{\small $\langle O_{f_0\eta}\,O_{G_{0^+}\eta}\rangle$}\\*[1.7mm]
\endfirsthead
\hline
\rule{0pt}{4.7mm}{\small $\langle O_{f_0\eta}\,O_{G_{0^+}\eta}\rangle$\quad(continued)}\\*[1.7mm]
\endhead
\hline\endfoot
\hline\endlastfoot
\begin{minipage}{\linewidth}
\setlength{\wickcellwidth}{\dimexpr(\linewidth-10mm)/3\relax}
\hbox to \linewidth{%
\begin{minipage}[c][29.5000mm][c]{\wickcellwidth}\centering
\wickfitart{\includegraphics[page=60,trim=2mm 2mm 2mm 2mm,clip]{wick_appendix/figures/wick_panels.pdf}}
\end{minipage}%
\hspace{5mm}%
\begin{minipage}[c][29.5000mm][c]{\wickcellwidth}\centering
\wickfitart{\includegraphics[page=61,trim=2mm 2mm 2mm 2mm,clip]{wick_appendix/figures/wick_panels.pdf}}
\end{minipage}%
\hspace{5mm}%
\begin{minipage}[c][29.5000mm][c]{\wickcellwidth}\centering
\wickfitart{\includegraphics[page=62,trim=2mm 2mm 2mm 2mm,clip]{wick_appendix/figures/wick_panels.pdf}}
\end{minipage}%
\hfil}
\end{minipage}\\[2.0mm]
\begin{minipage}{\linewidth}
\setlength{\wickcellwidth}{\dimexpr(\linewidth-10mm)/3\relax}
\hbox to \linewidth{%
\begin{minipage}[c][23.0000mm][c]{\wickcellwidth}\centering
\wickfitart{\includegraphics[page=63,trim=2mm 2mm 2mm 2mm,clip]{wick_appendix/figures/wick_panels.pdf}}
\end{minipage}%
\hfil}
\end{minipage}\\[2.0mm]
\end{longtable}
\par\vskip 3mm\penalty0
\begin{longtable}{@{}|p{\dimexpr\linewidth-2\tabcolsep-2\arrayrulewidth\relax}|@{}}
\hline
\rule{0pt}{4.7mm}{\small $\langle O_{f_0\eta}\,O_{3\eta}\rangle$}\\*[1.7mm]
\endfirsthead
\hline
\rule{0pt}{4.7mm}{\small $\langle O_{f_0\eta}\,O_{3\eta}\rangle$\quad(continued)}\\*[1.7mm]
\endhead
\hline\endfoot
\endlastfoot
\begin{minipage}{\linewidth}
\setlength{\wickcellwidth}{\dimexpr(\linewidth-10mm)/3\relax}
\hbox to \linewidth{%
\begin{minipage}[c][28.5000mm][c]{\wickcellwidth}\centering
\wickfitart{\includegraphics[page=64,trim=2mm 2mm 2mm 2mm,clip]{wick_appendix/figures/wick_panels.pdf}}
\end{minipage}%
\hspace{5mm}%
\begin{minipage}[c][28.5000mm][c]{\wickcellwidth}\centering
\wickfitart{\includegraphics[page=65,trim=2mm 2mm 2mm 2mm,clip]{wick_appendix/figures/wick_panels.pdf}}
\end{minipage}%
\hspace{5mm}%
\begin{minipage}[c][28.5000mm][c]{\wickcellwidth}\centering
\wickfitart{\includegraphics[page=66,trim=2mm 2mm 2mm 2mm,clip]{wick_appendix/figures/wick_panels.pdf}}
\end{minipage}%
\hfil}
\end{minipage}\\[2.0mm]
\begin{minipage}{\linewidth}
\setlength{\wickcellwidth}{\dimexpr(\linewidth-10mm)/3\relax}
\hbox to \linewidth{%
\begin{minipage}[c][30.5000mm][c]{\wickcellwidth}\centering
\wickfitart{\includegraphics[page=67,trim=2mm 2mm 2mm 2mm,clip]{wick_appendix/figures/wick_panels.pdf}}
\end{minipage}%
\hspace{5mm}%
\begin{minipage}[c][30.5000mm][c]{\wickcellwidth}\centering
\wickfitart{\includegraphics[page=68,trim=2mm 2mm 2mm 2mm,clip]{wick_appendix/figures/wick_panels.pdf}}
\end{minipage}%
\hspace{5mm}%
\begin{minipage}[c][30.5000mm][c]{\wickcellwidth}\centering
\wickfitart{\includegraphics[page=69,trim=2mm 2mm 2mm 2mm,clip]{wick_appendix/figures/wick_panels.pdf}}
\end{minipage}%
\hfil}
\end{minipage}\\[2.0mm]
\begin{minipage}{\linewidth}
\setlength{\wickcellwidth}{\dimexpr(\linewidth-10mm)/3\relax}
\hbox to \linewidth{%
\begin{minipage}[c][34.5000mm][c]{\wickcellwidth}\centering
\wickfitart{\includegraphics[page=70,trim=2mm 2mm 2mm 2mm,clip]{wick_appendix/figures/wick_panels.pdf}}
\end{minipage}%
\hspace{5mm}%
\begin{minipage}[c][34.5000mm][c]{\wickcellwidth}\centering
\wickfitart{\includegraphics[page=71,trim=2mm 2mm 2mm 2mm,clip]{wick_appendix/figures/wick_panels.pdf}}
\end{minipage}%
\hspace{5mm}%
\begin{minipage}[c][34.5000mm][c]{\wickcellwidth}\centering
\wickfitart{\includegraphics[page=72,trim=2mm 2mm 2mm 2mm,clip]{wick_appendix/figures/wick_panels.pdf}}
\end{minipage}%
\hfil}
\end{minipage}\\[2.0mm]
\begin{minipage}{\linewidth}
\setlength{\wickcellwidth}{\dimexpr(\linewidth-10mm)/3\relax}
\hbox to \linewidth{%
\begin{minipage}[c][32.5000mm][c]{\wickcellwidth}\centering
\wickfitart{\includegraphics[page=73,trim=2mm 2mm 2mm 2mm,clip]{wick_appendix/figures/wick_panels.pdf}}
\end{minipage}%
\hspace{5mm}%
\begin{minipage}[c][32.5000mm][c]{\wickcellwidth}\centering
\wickfitart{\includegraphics[page=74,trim=2mm 2mm 2mm 2mm,clip]{wick_appendix/figures/wick_panels.pdf}}
\end{minipage}%
\hspace{5mm}%
\begin{minipage}[c][32.5000mm][c]{\wickcellwidth}\centering
\wickfitart{\includegraphics[page=75,trim=2mm 2mm 2mm 2mm,clip]{wick_appendix/figures/wick_panels.pdf}}
\end{minipage}%
\hfil}
\end{minipage}\\[2.0mm]
\begin{minipage}{\linewidth}
\setlength{\wickcellwidth}{\dimexpr(\linewidth-10mm)/3\relax}
\hbox to \linewidth{%
\begin{minipage}[c][29.0000mm][c]{\wickcellwidth}\centering
\wickfitart{\includegraphics[page=76,trim=2mm 2mm 2mm 2mm,clip]{wick_appendix/figures/wick_panels.pdf}}
\end{minipage}%
\hspace{5mm}%
\begin{minipage}[c][29.0000mm][c]{\wickcellwidth}\centering
\wickfitart{\includegraphics[page=77,trim=2mm 2mm 2mm 2mm,clip]{wick_appendix/figures/wick_panels.pdf}}
\end{minipage}%
\hspace{5mm}%
\begin{minipage}[c][29.0000mm][c]{\wickcellwidth}\centering
\wickfitart{\includegraphics[page=78,trim=2mm 2mm 2mm 2mm,clip]{wick_appendix/figures/wick_panels.pdf}}
\end{minipage}%
\hfil}
\end{minipage}\\[2.0mm]
\begin{minipage}{\linewidth}
\setlength{\wickcellwidth}{\dimexpr(\linewidth-10mm)/3\relax}
\hbox to \linewidth{%
\begin{minipage}[c][28.0000mm][c]{\wickcellwidth}\centering
\wickfitart{\includegraphics[page=79,trim=2mm 2mm 2mm 2mm,clip]{wick_appendix/figures/wick_panels.pdf}}
\end{minipage}%
\hspace{5mm}%
\begin{minipage}[c][28.0000mm][c]{\wickcellwidth}\centering
\wickfitart{\includegraphics[page=80,trim=2mm 2mm 2mm 2mm,clip]{wick_appendix/figures/wick_panels.pdf}}
\end{minipage}%
\hspace{5mm}%
\begin{minipage}[c][28.0000mm][c]{\wickcellwidth}\centering
\wickfitart{\includegraphics[page=81,trim=2mm 2mm 2mm 2mm,clip]{wick_appendix/figures/wick_panels.pdf}}
\end{minipage}%
\hfil}
\end{minipage}\\*
\noalign{\nobreak\hrule height\arrayrulewidth\nobreak}
\multicolumn{1}{@{}p{\linewidth}@{}}{%
\begin{minipage}{\linewidth}
\wickcaption{\wickCaptionFzeroEta}{\label{fig:wick-f0eta}}
\end{minipage}}\\
\end{longtable}
\par\vskip 3mm\penalty0
\wickgroupstart
{\fontsize{11}{13}\selectfont $G_{0^+}\eta$}\par\nopagebreak[4]\vskip 2.5mm
\setlength{\wickslotwidth}{\dimexpr(\linewidth-10mm)/3\relax}
\noindent\hbox to \linewidth{%
\fbox{\begin{minipage}[t]{\dimexpr3\wickslotwidth+10mm-2\fboxsep-2\fboxrule\relax}
{\small\strut $\langle O_{G_{0^+}\eta}\,O_{G_{0^+}\eta}\rangle$}\par\vskip 1.7mm
\setlength{\wickcellwidth}{\dimexpr(\linewidth-5mm)/2\relax}
\hbox to \linewidth{%
\begin{minipage}[c][23.0000mm][c]{\wickcellwidth}\centering
\wickfitart{\includegraphics[page=82,trim=2mm 2mm 2mm 2mm,clip]{wick_appendix/figures/wick_panels.pdf}}
\end{minipage}%
\hspace{5mm}%
\begin{minipage}[c][23.0000mm][c]{\wickcellwidth}\centering
\wickfitart{\includegraphics[page=83,trim=2mm 2mm 2mm 2mm,clip]{wick_appendix/figures/wick_panels.pdf}}
\end{minipage}%
\hfil}
\end{minipage}}%
\hfil}\par\vskip 3mm\penalty0
\begin{longtable}{@{}|p{\dimexpr\linewidth-2\tabcolsep-2\arrayrulewidth\relax}|@{}}
\hline
\rule{0pt}{4.7mm}{\small $\langle O_{G_{0^+}\eta}\,O_{3\eta}\rangle$}\\*[1.7mm]
\endfirsthead
\hline
\rule{0pt}{4.7mm}{\small $\langle O_{G_{0^+}\eta}\,O_{3\eta}\rangle$\quad(continued)}\\*[1.7mm]
\endhead
\hline\endfoot
\endlastfoot
\begin{minipage}{\linewidth}
\setlength{\wickcellwidth}{\dimexpr(\linewidth-10mm)/3\relax}
\hbox to \linewidth{%
\begin{minipage}[c][29.0000mm][c]{\wickcellwidth}\centering
\wickfitart{\includegraphics[page=84,trim=2mm 2mm 2mm 2mm,clip]{wick_appendix/figures/wick_panels.pdf}}
\end{minipage}%
\hspace{5mm}%
\begin{minipage}[c][29.0000mm][c]{\wickcellwidth}\centering
\wickfitart{\includegraphics[page=85,trim=2mm 2mm 2mm 2mm,clip]{wick_appendix/figures/wick_panels.pdf}}
\end{minipage}%
\hspace{5mm}%
\begin{minipage}[c][29.0000mm][c]{\wickcellwidth}\centering
\wickfitart{\includegraphics[page=86,trim=2mm 2mm 2mm 2mm,clip]{wick_appendix/figures/wick_panels.pdf}}
\end{minipage}%
\hfil}
\end{minipage}\\[2.0mm]
\begin{minipage}{\linewidth}
\setlength{\wickcellwidth}{\dimexpr(\linewidth-10mm)/3\relax}
\hbox to \linewidth{%
\begin{minipage}[c][29.0000mm][c]{\wickcellwidth}\centering
\wickfitart{\includegraphics[page=87,trim=2mm 2mm 2mm 2mm,clip]{wick_appendix/figures/wick_panels.pdf}}
\end{minipage}%
\hspace{5mm}%
\begin{minipage}[c][29.0000mm][c]{\wickcellwidth}\centering
\wickfitart{\includegraphics[page=88,trim=2mm 2mm 2mm 2mm,clip]{wick_appendix/figures/wick_panels.pdf}}
\end{minipage}%
\hspace{5mm}%
\begin{minipage}[c][29.0000mm][c]{\wickcellwidth}\centering
\wickfitart{\includegraphics[page=89,trim=2mm 2mm 2mm 2mm,clip]{wick_appendix/figures/wick_panels.pdf}}
\end{minipage}%
\hfil}
\end{minipage}\\[2.0mm]
\begin{minipage}{\linewidth}
\setlength{\wickcellwidth}{\dimexpr(\linewidth-10mm)/3\relax}
\hbox to \linewidth{%
\begin{minipage}[c][28.0000mm][c]{\wickcellwidth}\centering
\wickfitart{\includegraphics[page=90,trim=2mm 2mm 2mm 2mm,clip]{wick_appendix/figures/wick_panels.pdf}}
\end{minipage}%
\hfil}
\end{minipage}\\*
\noalign{\nobreak\hrule height\arrayrulewidth\nobreak}
\multicolumn{1}{@{}p{\linewidth}@{}}{%
\begin{minipage}{\linewidth}
\wickcaption{\wickCaptionGplusEta}{\label{fig:wick-gpluseta}}
\end{minipage}}\\
\end{longtable}
\par\vskip 3mm\penalty0
\wickgroupstart
{\fontsize{11}{13}\selectfont $3\eta$}\par\nopagebreak[4]\vskip 2.5mm
\begin{longtable}{@{}|p{\dimexpr\linewidth-2\tabcolsep-2\arrayrulewidth\relax}|@{}}
\hline
\rule{0pt}{4.7mm}{\small $\langle O_{3\eta}\,O_{3\eta}\rangle$}\\*[1.7mm]
\endfirsthead
\hline
\rule{0pt}{4.7mm}{\small $\langle O_{3\eta}\,O_{3\eta}\rangle$\quad(continued)}\\*[1.7mm]
\endhead
\hline\endfoot
\endlastfoot
\begin{minipage}{\linewidth}
\setlength{\wickcellwidth}{\dimexpr(\linewidth-10mm)/3\relax}
\hbox to \linewidth{%
\begin{minipage}[c][29.0000mm][c]{\wickcellwidth}\centering
\wickfitart{\includegraphics[page=91,trim=2mm 2mm 2mm 2mm,clip]{wick_appendix/figures/wick_panels.pdf}}
\end{minipage}%
\hspace{5mm}%
\begin{minipage}[c][29.0000mm][c]{\wickcellwidth}\centering
\wickfitart{\includegraphics[page=92,trim=2mm 2mm 2mm 2mm,clip]{wick_appendix/figures/wick_panels.pdf}}
\end{minipage}%
\hspace{5mm}%
\begin{minipage}[c][29.0000mm][c]{\wickcellwidth}\centering
\wickfitart{\includegraphics[page=93,trim=2mm 2mm 2mm 2mm,clip]{wick_appendix/figures/wick_panels.pdf}}
\end{minipage}%
\hfil}
\end{minipage}\\[2.0mm]
\begin{minipage}{\linewidth}
\setlength{\wickcellwidth}{\dimexpr(\linewidth-10mm)/3\relax}
\hbox to \linewidth{%
\begin{minipage}[c][29.0000mm][c]{\wickcellwidth}\centering
\wickfitart{\includegraphics[page=94,trim=2mm 2mm 2mm 2mm,clip]{wick_appendix/figures/wick_panels.pdf}}
\end{minipage}%
\hspace{5mm}%
\begin{minipage}[c][29.0000mm][c]{\wickcellwidth}\centering
\wickfitart{\includegraphics[page=95,trim=2mm 2mm 2mm 2mm,clip]{wick_appendix/figures/wick_panels.pdf}}
\end{minipage}%
\hspace{5mm}%
\begin{minipage}[c][29.0000mm][c]{\wickcellwidth}\centering
\wickfitart{\includegraphics[page=96,trim=2mm 2mm 2mm 2mm,clip]{wick_appendix/figures/wick_panels.pdf}}
\end{minipage}%
\hfil}
\end{minipage}\\[2.0mm]
\begin{minipage}{\linewidth}
\setlength{\wickcellwidth}{\dimexpr(\linewidth-10mm)/3\relax}
\hbox to \linewidth{%
\begin{minipage}[c][29.0000mm][c]{\wickcellwidth}\centering
\wickfitart{\includegraphics[page=97,trim=2mm 2mm 2mm 2mm,clip]{wick_appendix/figures/wick_panels.pdf}}
\end{minipage}%
\hspace{5mm}%
\begin{minipage}[c][29.0000mm][c]{\wickcellwidth}\centering
\wickfitart{\includegraphics[page=98,trim=2mm 2mm 2mm 2mm,clip]{wick_appendix/figures/wick_panels.pdf}}
\end{minipage}%
\hspace{5mm}%
\begin{minipage}[c][29.0000mm][c]{\wickcellwidth}\centering
\wickfitart{\includegraphics[page=99,trim=2mm 2mm 2mm 2mm,clip]{wick_appendix/figures/wick_panels.pdf}}
\end{minipage}%
\hfil}
\end{minipage}\\[2.0mm]
\begin{minipage}{\linewidth}
\setlength{\wickcellwidth}{\dimexpr(\linewidth-10mm)/3\relax}
\hbox to \linewidth{%
\begin{minipage}[c][29.0000mm][c]{\wickcellwidth}\centering
\wickfitart{\includegraphics[page=100,trim=2mm 2mm 2mm 2mm,clip]{wick_appendix/figures/wick_panels.pdf}}
\end{minipage}%
\hspace{5mm}%
\begin{minipage}[c][29.0000mm][c]{\wickcellwidth}\centering
\wickfitart{\includegraphics[page=101,trim=2mm 2mm 2mm 2mm,clip]{wick_appendix/figures/wick_panels.pdf}}
\end{minipage}%
\hspace{5mm}%
\begin{minipage}[c][29.0000mm][c]{\wickcellwidth}\centering
\wickfitart{\includegraphics[page=102,trim=2mm 2mm 2mm 2mm,clip]{wick_appendix/figures/wick_panels.pdf}}
\end{minipage}%
\hfil}
\end{minipage}\\[2.0mm]
\begin{minipage}{\linewidth}
\setlength{\wickcellwidth}{\dimexpr(\linewidth-10mm)/3\relax}
\hbox to \linewidth{%
\begin{minipage}[c][25.0000mm][c]{\wickcellwidth}\centering
\wickfitart{\includegraphics[page=103,trim=2mm 2mm 2mm 2mm,clip]{wick_appendix/figures/wick_panels.pdf}}
\end{minipage}%
\hspace{5mm}%
\begin{minipage}[c][25.0000mm][c]{\wickcellwidth}\centering
\wickfitart{\includegraphics[page=104,trim=2mm 2mm 2mm 2mm,clip]{wick_appendix/figures/wick_panels.pdf}}
\end{minipage}%
\hspace{5mm}%
\begin{minipage}[c][25.0000mm][c]{\wickcellwidth}\centering
\wickfitart{\includegraphics[page=105,trim=2mm 2mm 2mm 2mm,clip]{wick_appendix/figures/wick_panels.pdf}}
\end{minipage}%
\hfil}
\end{minipage}\\[2.0mm]
\begin{minipage}{\linewidth}
\setlength{\wickcellwidth}{\dimexpr(\linewidth-10mm)/3\relax}
\hbox to \linewidth{%
\begin{minipage}[c][29.0000mm][c]{\wickcellwidth}\centering
\wickfitart{\includegraphics[page=106,trim=2mm 2mm 2mm 2mm,clip]{wick_appendix/figures/wick_panels.pdf}}
\end{minipage}%
\hspace{5mm}%
\begin{minipage}[c][29.0000mm][c]{\wickcellwidth}\centering
\wickfitart{\includegraphics[page=107,trim=2mm 2mm 2mm 2mm,clip]{wick_appendix/figures/wick_panels.pdf}}
\end{minipage}%
\hspace{5mm}%
\begin{minipage}[c][29.0000mm][c]{\wickcellwidth}\centering
\wickfitart{\includegraphics[page=108,trim=2mm 2mm 2mm 2mm,clip]{wick_appendix/figures/wick_panels.pdf}}
\end{minipage}%
\hfil}
\end{minipage}\\[2.0mm]
\begin{minipage}{\linewidth}
\setlength{\wickcellwidth}{\dimexpr(\linewidth-10mm)/3\relax}
\hbox to \linewidth{%
\begin{minipage}[c][29.0000mm][c]{\wickcellwidth}\centering
\wickfitart{\includegraphics[page=109,trim=2mm 2mm 2mm 2mm,clip]{wick_appendix/figures/wick_panels.pdf}}
\end{minipage}%
\hspace{5mm}%
\begin{minipage}[c][29.0000mm][c]{\wickcellwidth}\centering
\wickfitart{\includegraphics[page=110,trim=2mm 2mm 2mm 2mm,clip]{wick_appendix/figures/wick_panels.pdf}}
\end{minipage}%
\hspace{5mm}%
\begin{minipage}[c][29.0000mm][c]{\wickcellwidth}\centering
\wickfitart{\includegraphics[page=111,trim=2mm 2mm 2mm 2mm,clip]{wick_appendix/figures/wick_panels.pdf}}
\end{minipage}%
\hfil}
\end{minipage}\\[2.0mm]
\begin{minipage}{\linewidth}
\setlength{\wickcellwidth}{\dimexpr(\linewidth-10mm)/3\relax}
\hbox to \linewidth{%
\begin{minipage}[c][29.0000mm][c]{\wickcellwidth}\centering
\wickfitart{\includegraphics[page=112,trim=2mm 2mm 2mm 2mm,clip]{wick_appendix/figures/wick_panels.pdf}}
\end{minipage}%
\hspace{5mm}%
\begin{minipage}[c][29.0000mm][c]{\wickcellwidth}\centering
\wickfitart{\includegraphics[page=113,trim=2mm 2mm 2mm 2mm,clip]{wick_appendix/figures/wick_panels.pdf}}
\end{minipage}%
\hspace{5mm}%
\begin{minipage}[c][29.0000mm][c]{\wickcellwidth}\centering
\wickfitart{\includegraphics[page=114,trim=2mm 2mm 2mm 2mm,clip]{wick_appendix/figures/wick_panels.pdf}}
\end{minipage}%
\hfil}
\end{minipage}\\[2.0mm]
\begin{minipage}{\linewidth}
\setlength{\wickcellwidth}{\dimexpr(\linewidth-10mm)/3\relax}
\hbox to \linewidth{%
\begin{minipage}[c][29.0000mm][c]{\wickcellwidth}\centering
\wickfitart{\includegraphics[page=115,trim=2mm 2mm 2mm 2mm,clip]{wick_appendix/figures/wick_panels.pdf}}
\end{minipage}%
\hspace{5mm}%
\begin{minipage}[c][29.0000mm][c]{\wickcellwidth}\centering
\wickfitart{\includegraphics[page=116,trim=2mm 2mm 2mm 2mm,clip]{wick_appendix/figures/wick_panels.pdf}}
\end{minipage}%
\hspace{5mm}%
\begin{minipage}[c][29.0000mm][c]{\wickcellwidth}\centering
\wickfitart{\includegraphics[page=117,trim=2mm 2mm 2mm 2mm,clip]{wick_appendix/figures/wick_panels.pdf}}
\end{minipage}%
\hfil}
\end{minipage}\\[2.0mm]
\begin{minipage}{\linewidth}
\setlength{\wickcellwidth}{\dimexpr(\linewidth-10mm)/3\relax}
\hbox to \linewidth{%
\begin{minipage}[c][29.0000mm][c]{\wickcellwidth}\centering
\wickfitart{\includegraphics[page=118,trim=2mm 2mm 2mm 2mm,clip]{wick_appendix/figures/wick_panels.pdf}}
\end{minipage}%
\hspace{5mm}%
\begin{minipage}[c][29.0000mm][c]{\wickcellwidth}\centering
\wickfitart{\includegraphics[page=119,trim=2mm 2mm 2mm 2mm,clip]{wick_appendix/figures/wick_panels.pdf}}
\end{minipage}%
\hspace{5mm}%
\begin{minipage}[c][29.0000mm][c]{\wickcellwidth}\centering
\wickfitart{\includegraphics[page=120,trim=2mm 2mm 2mm 2mm,clip]{wick_appendix/figures/wick_panels.pdf}}
\end{minipage}%
\hfil}
\end{minipage}\\[2.0mm]
\begin{minipage}{\linewidth}
\setlength{\wickcellwidth}{\dimexpr(\linewidth-10mm)/3\relax}
\hbox to \linewidth{%
\begin{minipage}[c][29.0000mm][c]{\wickcellwidth}\centering
\wickfitart{\includegraphics[page=121,trim=2mm 2mm 2mm 2mm,clip]{wick_appendix/figures/wick_panels.pdf}}
\end{minipage}%
\hspace{5mm}%
\begin{minipage}[c][29.0000mm][c]{\wickcellwidth}\centering
\wickfitart{\includegraphics[page=122,trim=2mm 2mm 2mm 2mm,clip]{wick_appendix/figures/wick_panels.pdf}}
\end{minipage}%
\hspace{5mm}%
\begin{minipage}[c][29.0000mm][c]{\wickcellwidth}\centering
\wickfitart{\includegraphics[page=123,trim=2mm 2mm 2mm 2mm,clip]{wick_appendix/figures/wick_panels.pdf}}
\end{minipage}%
\hfil}
\end{minipage}\\[2.0mm]
\begin{minipage}{\linewidth}
\setlength{\wickcellwidth}{\dimexpr(\linewidth-10mm)/3\relax}
\hbox to \linewidth{%
\begin{minipage}[c][29.0000mm][c]{\wickcellwidth}\centering
\wickfitart{\includegraphics[page=124,trim=2mm 2mm 2mm 2mm,clip]{wick_appendix/figures/wick_panels.pdf}}
\end{minipage}%
\hspace{5mm}%
\begin{minipage}[c][29.0000mm][c]{\wickcellwidth}\centering
\wickfitart{\includegraphics[page=125,trim=2mm 2mm 2mm 2mm,clip]{wick_appendix/figures/wick_panels.pdf}}
\end{minipage}%
\hspace{5mm}%
\begin{minipage}[c][29.0000mm][c]{\wickcellwidth}\centering
\wickfitart{\includegraphics[page=126,trim=2mm 2mm 2mm 2mm,clip]{wick_appendix/figures/wick_panels.pdf}}
\end{minipage}%
\hfil}
\end{minipage}\\[2.0mm]
\begin{minipage}{\linewidth}
\setlength{\wickcellwidth}{\dimexpr(\linewidth-10mm)/3\relax}
\hbox to \linewidth{%
\begin{minipage}[c][28.0000mm][c]{\wickcellwidth}\centering
\wickfitart{\includegraphics[page=127,trim=2mm 2mm 2mm 2mm,clip]{wick_appendix/figures/wick_panels.pdf}}
\end{minipage}%
\hspace{5mm}%
\begin{minipage}[c][28.0000mm][c]{\wickcellwidth}\centering
\wickfitart{\includegraphics[page=128,trim=2mm 2mm 2mm 2mm,clip]{wick_appendix/figures/wick_panels.pdf}}
\end{minipage}%
\hfil}
\end{minipage}\\*
\noalign{\nobreak\hrule height\arrayrulewidth\nobreak}
\multicolumn{1}{@{}p{\linewidth}@{}}{%
\begin{minipage}{\linewidth}
\wickcaption{\wickCaptionThreeEta}{\label{fig:wick-eta3}}
\end{minipage}}\\
\end{longtable}
\par\vskip 3mm\penalty0
\ifdefined\onecolumngrid\clearpage\fi
\wickrestoregrid
\endgroup

\section{S2. Four-operator GEVP analysis of the $\eta$ sector}
We construct optimized interpolators from a four-operator basis
consisting of three zero-momentum pseudoscalar bilinears
$\mathcal O_{\gamma_5}^{(r)}$ with $r/a_s=0,1,2$ and the
chromomagnetic operator $\mathcal O_B=\sum_i\bar s\gamma_i B_i s$.
Each displaced bilinear is averaged over the positive and negative
spatial-axis directions, with a gauge transporter connecting the
quark fields. The chromomagnetic operator is included to give the
basis sensitivity to pseudoscalar hybrid excitations.

We solve the corresponding $4\times4$ GEVP at
$(t_0,t_d)/a_t=(2,3)$ and use the resulting eigenvectors to project
the correlators at all time separations. In this subsection,
$n=0,1,2,3$ labels these four projected channels.
The calculation includes connected and disconnected quark-line
contractions and uses 4880 configurations, with all 128 source times
averaged per configuration. Statistical uncertainties are estimated
with a block jackknife using blocks of eight configurations per
Monte Carlo stream.

\begin{figure*}[!t]
\centering
\includegraphics[width=0.94\textwidth]{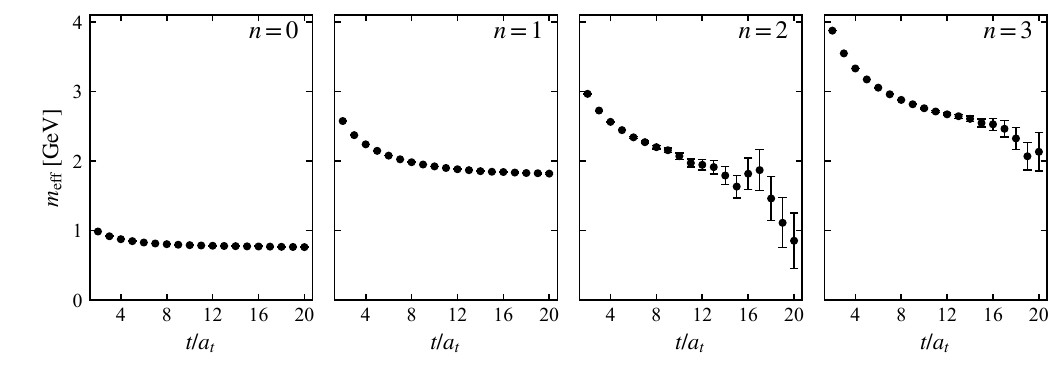}
\caption{
Logarithmic effective masses
$a_t^{-1}\ln[\bar C_{nn}(t)/\bar C_{nn}(t+a_t)]$
of all four fixed GEVP projections at $(t_0,t_d)/a_t=(2,3)$.
Panels are labeled by the channel index $n$ in the four-operator
analysis. Error bars denote block-jackknife statistical
uncertainties. The $n=0,1,3$ projections are retained for constructing
the optimized interpolators used in the main text.}
\label{fig:eta-four-meff}
\end{figure*}

Figure~\ref{fig:eta-four-meff} shows the logarithmic effective masses
of all four projected correlators. The $n=0,1,3$ channels have
distinguishable effective-mass signals in the ground-state,
first-excited, and higher-energy regions, respectively.
The $n=2$ effective mass approaches that of $n=1$ at intermediate
time separations, while its statistical uncertainty grows
substantially. These data do not allow us to reliably identify
an additional energy level from this channel.
We therefore retain only the $n=0,1,3$ projections and denote
their optimized interpolators by $\mathcal O_\eta$,
$\mathcal O_{\eta^*}$, and $\mathcal O_H$, respectively.
These three interpolators are used in the extended correlation
matrix of the main text together with the multihadron and glueball
interpolators.

\providecommand{\ket}[1]{\lvert #1\rangle}

\section{S3. Correlator fits and effective masses}\label{sec:supp-fits}
\subsection{Projected correlators and the fit model}
We now consider the eight-operator correlation matrix introduced in the main text and retain its state labels \(\ket{n}\), \(n=0,\ldots,7\). We denote the corresponding projected correlators by \(H_n(t)\equiv\bar C_{nn}(t)\).
The eigenvectors are normalized with respect to the metric,
$v^{(n)\dagger}C(t_0)v^{(m)}=\delta_{nm}$.For the energy analysis,
we use two variational reference times, $t_0/a_t=1$ and $2$, together with the corresponding diagonalization time $t_d=t_0+a_t$. The projection vectors fixed at each reference time are applied at all time separations.

For $\ket{0}$, $\ket{3}$ and $\ket{6}$, in order to reduce the effect of the constant term in the pseudoscalar channel, we fit
$H_n(t)-H_n(t+2a_t)$; for the remaining states we fit the unshifted $H_n(t)$.
To simplify the notation, we define
\begin{equation}
H_n^{(\delta)}(t)=
\begin{cases}
H_n(t),&\delta=0,\\
H_n(t)-H_n(t+\delta),&\delta>0.
\end{cases}\label{eq:shifted}
\end{equation}
The corresponding fit ansatz is
\begin{align}
H_n^{(\delta)}(t)&=\sum_{j=0}^{N_n-1}A_{nj}^{\,2}K_\delta(E_{nj},t),\label{eq:model}\\
K(E,t)&=e^{-Et}+e^{-E(T-t)},\qquad T=128a_t,\label{eq:periodic}\\
K_\delta(E,t)&=
\begin{cases}
K(E,t),&\delta=0,\\
K(E,t)-K(E,t+\delta),&\delta>0.
\end{cases}\label{eq:kernel}
\end{align}
Here $N_n$ is the number of states retained in the fit ansatz. Single-state models
($N_n=1$) are used for $\ket{5}$ and $\ket{7}$, and two-state models ($N_n=2$) for the remaining states.
The lowest fitted energy $E_{n0}$ provides an estimate of $E_n$ for each accepted fit.
At each reference time, we select a fixed overall time range and vary the lower and upper limits of the fit window within this range to assess the fit-range dependence. We perform correlated fits with prior constraints. The weights of the candidate fits are determined as described in \hyperref[sec:fit-average]{Sec.~S4}.

\subsection{Effective masses and representative fit curves}
\begin{figure*}[tp]\centering
\includegraphics[width=\textwidth]{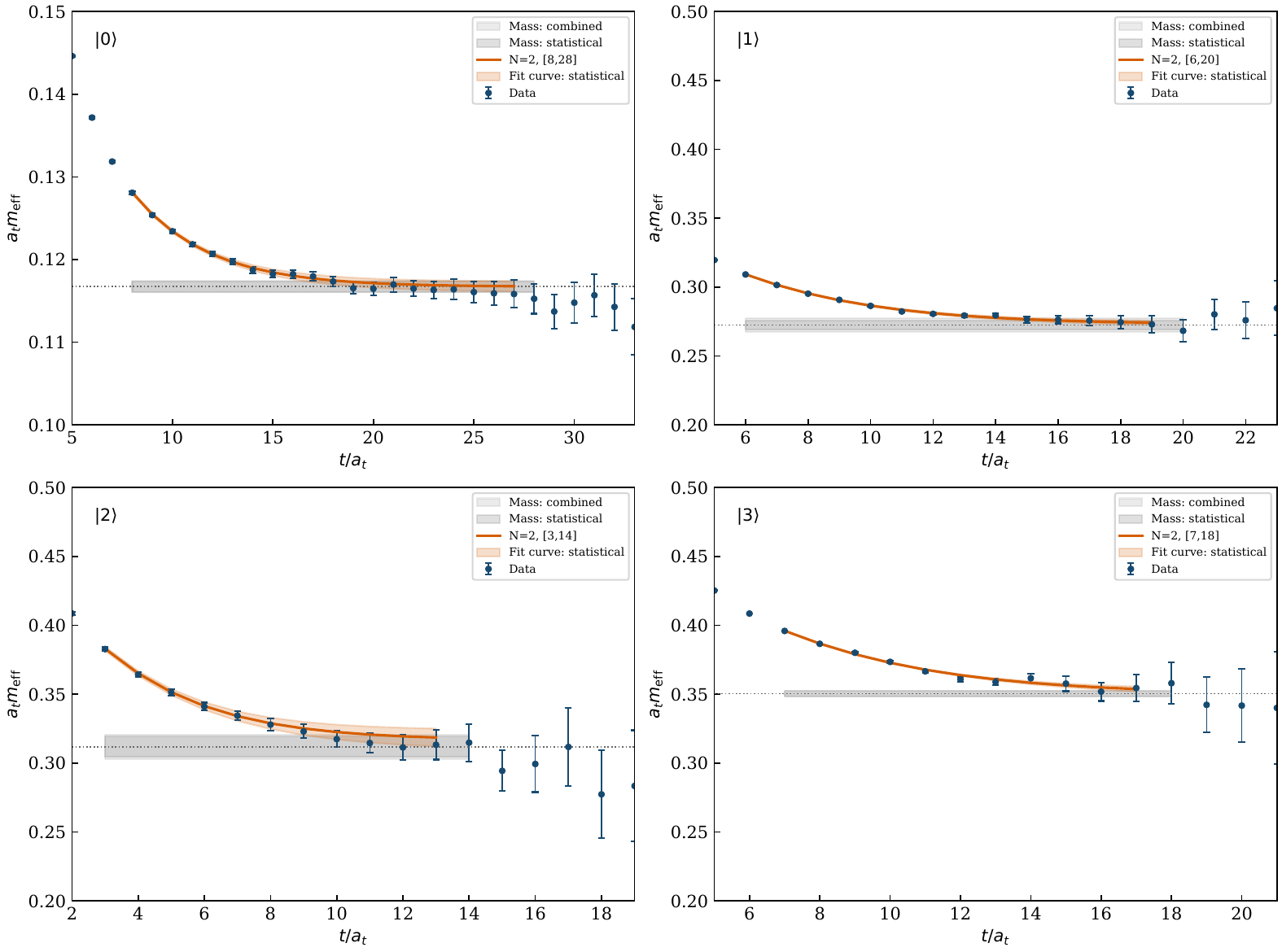}
\caption{Effective masses and representative fits for $\ket{0}$--$\ket{3}$ at
$(t_0,t_d)/a_t=(2,3)$. For each state, the representative fit has the smallest information criterion at this reference pair.
The error bars show jackknife statistical uncertainties; the orange bands give the pointwise statistical uncertainties of the two-state fit curves.
The dark gray and light gray bands denote the statistical and combined analysis uncertainties of the averaged energies, respectively, and the horizontal extent of each gray band indicates the representative fit interval.}
\label{fig:meff-low}\end{figure*}

\begin{figure*}[tp]\centering
\includegraphics[width=\textwidth]{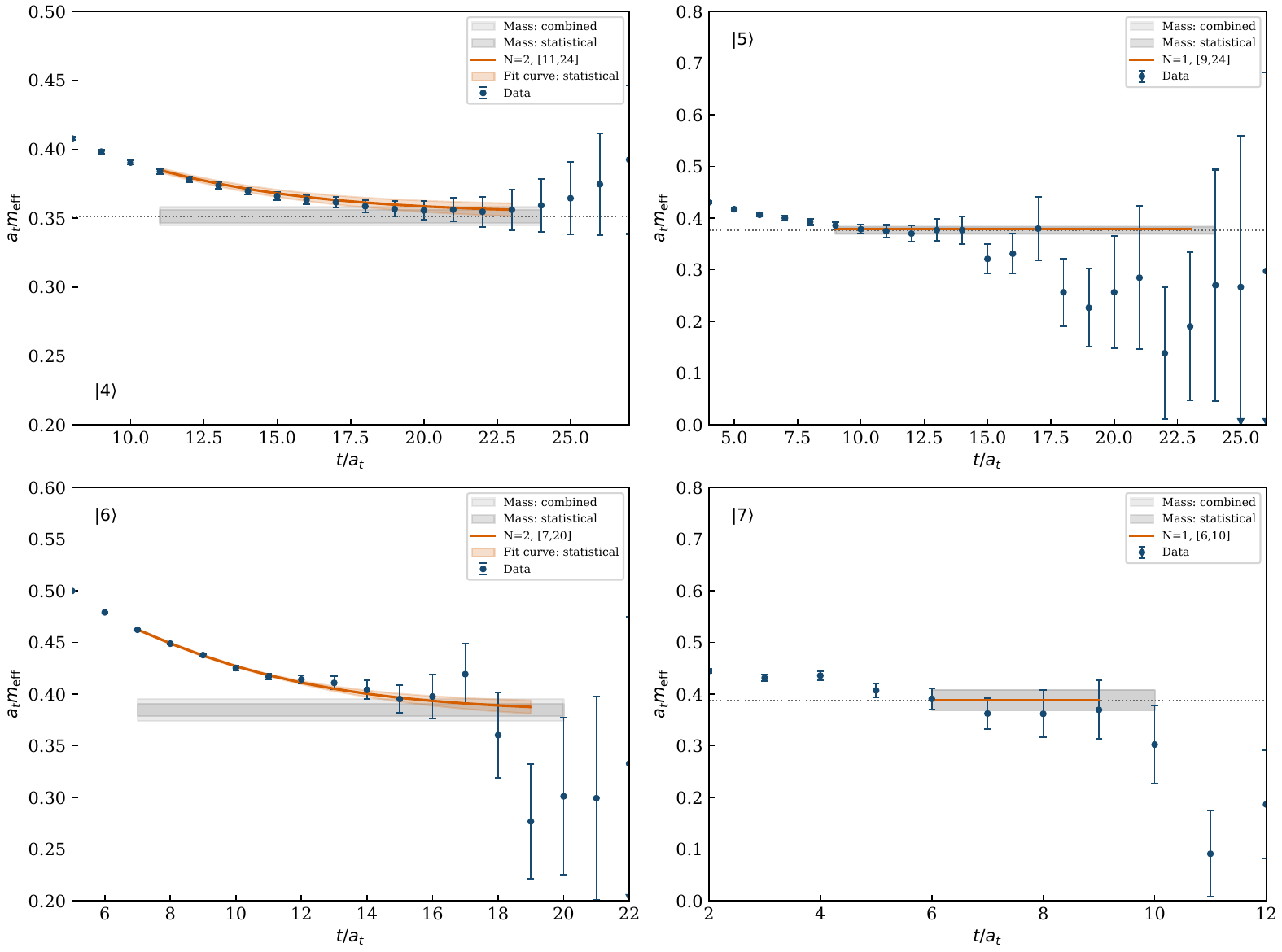}
\caption{Effective masses and representative fits for $\ket{4}$--$\ket{7}$; the reference-time pair and uncertainty conventions are the same as in Fig.~\ref{fig:meff-low}.
Single-state models are used for $\ket{5}$ and $\ket{7}$, and two-state models for $\ket{4}$ and $\ket{6}$.}
\label{fig:meff-high}\end{figure*}

The effective mass is defined implicitly using the same kernel as in the correlator fit:
\begin{equation}
\frac{H_n^{(\delta)}(t)}{H_n^{(\delta)}(t+a_t)}
=\frac{K_\delta(m_{\mathrm{eff}},t)}{K_\delta(m_{\mathrm{eff}},t+a_t)}.
\label{eq:meff}
\end{equation}
Figures~\ref{fig:meff-low} and~\ref{fig:meff-high} show the eight states at
$(t_0,t_d)/a_t=(2,3)$. The curves are obtained by transforming the fitted correlators through Eq.~\eqref{eq:meff}.

For each representative two-state fit, the orange band shows the pointwise statistical uncertainty obtained by evaluating the curve with the fitted parameters from each jackknife sample.
The dark gray and light gray horizontal bands denote the statistical and combined analysis uncertainties, respectively, of the target-state energy after averaging over windows and reference times.


\begin{figure}[tp]
\centering
\includegraphics[width=\columnwidth]{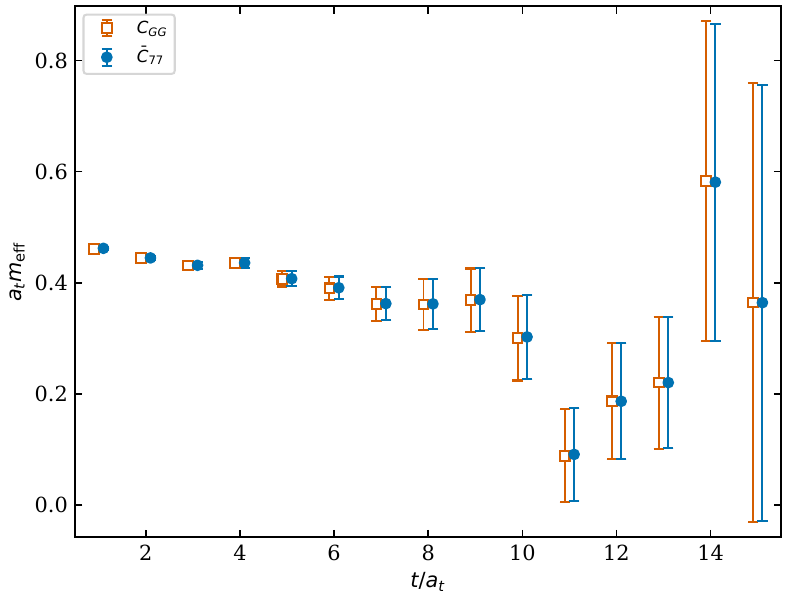}
\caption{
Comparison of the effective masses from the correlator of the
gluonic operator $C_{GG}(t)$ (open orange squares) and the projected
correlator $\bar C_{77}(t)$ of $\ket{7}$ (filled blue circles).
The error bars show jackknife statistical uncertainties.
For clarity, the points are displaced horizontally by $-0.10$
and $+0.10$ in $t/a_t$, respectively.
}
\label{fig:glue-B7-meff}
\end{figure}

Figure~\ref{fig:glue-B7-meff} compares the effective masses obtained
from the correlator of the gluonic operator $C_{GG}(t)$ and from
the projected correlator $\bar C_{77}(t)$ of $\ket{7}$.
Both data sets use the unshifted periodic kernel.
The effective masses from the two correlators nearly coincide
over the displayed Euclidean-time range.

\section{S4. Statistical analysis and model averaging}\label{sec:fit-average}
 The final spectrum and coupling analyses use 4832 gauge configurations, grouped into blocks of 32 consecutive configurations within each Monte Carlo stream. We perform delete-one-block jackknife resampling and use the same samples throughout these analyses.In each sample, we repeat the vacuum subtraction, correlation-matrix construction, GEVP analysis, energy fits, and normalized-overlap calculation, thereby propagating statistical fluctuations and their correlations through the analysis.

We compute the temporal covariance matrix over the fixed overall time range and normalize it by the standard deviations at each time slice. To stabilize the inversion, eigenvalues of this normalized covariance matrix below \(10^{-6}\) times its largest eigenvalue are raised to that threshold. We then rescale both matrix indices by the original standard deviations to obtain the regularized covariance matrix. Each fit window uses the corresponding submatrix. In the jackknife analysis every sample is refitted, while the covariance matrix and the window-averaging weights are held fixed at the values determined from the complete sample.

The fits use a positive-gap parametrization with $\Delta\epsilon_0=a_tE_{n0}$ and $\Delta\epsilon_1=a_t(E_{n1}-E_{n0})$. The Gaussian priors are $\log\Delta\epsilon_0=\log0.2\pm1.5$ and $\log\Delta\epsilon_1=\log0.25\pm1.5$, and the amplitude prior is $A_{nj}=0\pm3$; single-state models retain only the lowest energy and its amplitude. We retain fits with $Q\geq0.05$ for both the augmented and data-only fit statistics.

\subsection{Window and reference-time averaging}
Let $a=1,2$ label the two reference times
$t_0/a_t=1,2$, and let $w$ label the candidate windows at that reference time.
We use the Bayesian Akaike information criterion (BAIC)~\cite{NeilSitison2024} and the corresponding conditional weights:
\begin{align}
I_{aw}&=\chi^2_{\mathrm{data},aw}+2k+2d_{\mathrm{cut},aw},\label{eq:ic}\\
p_{aw}&=\frac{\exp[-(I_{aw}-I_{a,\min})/2]}
{\sum_{w'}\exp[-(I_{aw'}-I_{a,\min})/2]}.
\label{eq:weights}
\end{align}
Here $\chi^2_{\mathrm{data},aw}$ contains the data residuals only, $k=2N_n$ is the number of fit parameters, $I_{a,\min}$ is the minimum information criterion among the candidate windows at a given reference time, and $d_{\mathrm{cut},aw}$ is the number of time slices that this window discards relative to the fixed overall time range.
The $2d_{\mathrm{cut}}$ term accounts for the different data subsets used by the candidate fits.
We first average over windows at each reference time and then average the two reference times with equal weight:
\begin{equation}
\mu_a=\sum_w p_{aw}E_{aw},\qquad E=\frac12\sum_{a=1}^{2}\mu_a.
\label{eq:energy-average}
\end{equation}
Each jackknife sample yields
$E^{(b)}=\tfrac12\sum_{a,w}p_{aw}E_{aw}^{(b)}$ using the weights determined from the full sample, and the jackknife statistical uncertainty of the averaged energy is estimated from these samples.

\subsection{Energy error budget}
The contributions from window and reference-time uncertainties are defined as
\begin{align}
\sigma_{\mathrm{win}}^2&=\frac12\sum_a\sum_w p_{aw}(E_{aw}-\mu_a)^2,\\
\sigma_{t_0}^2&=\frac12\sum_a(\mu_a-E)^2.
\end{align}
The prior and covariance-regularization contribution is denoted
$\sigma_{\mathrm{pr}}$. For the averaged energy at fixed weights,
we subtract the linearly propagated data-noise variance from the
posterior variance and take the square root of the non-negative
part of the difference.
The reported combined analysis uncertainty of the energy is
\begin{equation}
\sigma_{\mathrm{ana}}^2=
\sigma_{\mathrm{stat}}^2+\sigma_{\mathrm{win}}^2+
\sigma_{t_0}^2+\sigma_{\mathrm{pr}}^2.
\label{eq:total-energy}
\end{equation}
Table~\ref{tab:error-budget} gives the numerical decomposition for each state. For \(\ket{7}\), only the window \(t/a_t\in[6,10]\) is used at each reference time, so its window-spread contribution is zero.

\begin{table*}[tp]\centering\small
\caption{Dimensionless energies $a_tE_n$ and their uncertainty components for the eight-operator basis. The value in parentheses is the combined analysis uncertainty. Small error components are quoted in scientific notation; entries are rounded.}
\label{tab:error-budget}\renewcommand{\arraystretch}{1.25}
\begin{ruledtabular}
\begin{tabular}{cccccc}
State & $a_tE_n$ & Statistical & Window & $t_0$ & Prior/regularization\\\hline
$\ket{0}$ & $0.11672(67)$ & $6.4\times10^{-4}$ & $2.0\times10^{-4}$ & $6.2\times10^{-6}$ & $2.1\times10^{-5}$\\
$\ket{1}$ & $0.2724(50)$ & $0.0034$ & $0.0036$ & $7.1\times10^{-5}$ & $4.1\times10^{-4}$\\
$\ket{2}$ & $0.3118(88)$ & $0.0074$ & $0.0044$ & $0.0016$ & $9.4\times10^{-4}$\\
$\ket{3}$ & $0.3504(19)$ & $0.0019$ & $1.4\times10^{-4}$ & $4.1\times10^{-4}$ & $7.4\times10^{-5}$\\
$\ket{4}$ & $0.3514(66)$ & $0.0048$ & $0.0042$ & $0.0018$ & $5.4\times10^{-4}$\\
$\ket{5}$ & $0.3768(80)$ & $0.0068$ & $0.0043$ & $8.9\times10^{-5}$ & $1.3\times10^{-4}$\\
$\ket{6}$ & $0.385(11)$ & $0.0062$ & $0.0077$ & $0.0043$ & $3.4\times10^{-4}$\\
$\ket{7}$ & $0.389(20)$ & $0.020$ & $0$ & $4.5\times10^{-4}$ & $7.6\times10^{-4}$\\
\end{tabular}
\end{ruledtabular}
\end{table*}

\section{S5. Operator couplings and basis dependence}\label{sec:supp-overlaps}
We describe the extraction and uncertainty analysis of the normalized
squared overlaps shown in Fig.~\ref{fig:corr-b} of the main text,
followed by a comparison of the spectra obtained with the seven-
and eight-operator bases.

Following the notation of the main text,
$\mathcal Z_i^{(n)}=\langle\Omega|\mathcal O_i|n\rangle$
denotes the operator overlap. Using GEVP eigenvectors normalized
with the $C(t_0)$ metric, its magnitude is estimated in the
forward-propagation approximation as
\begin{equation}
\begin{aligned}
|\mathcal Z_i^{(n)}|
&\simeq \sqrt{2E_n}\,e^{E_nt_0/2}
\left|[C(t_0)v^{(n)}]_i\right|,\\
|Z_i^{(n)}|^2
&\equiv
\frac{|\mathcal Z_i^{(n)}|^2}
{\sum_{m=0}^{7}|\mathcal Z_i^{(m)}|^2}.
\end{aligned}
\label{eq:overlap}
\end{equation}
The normalization is performed over the eight states for each
operator, so that $\sum_n|Z_i^{(n)}|^2=1$.

\subsection{Coupling averaging and uncertainties}
We average the couplings with equal weights over four reference-time pairs: $(t_0,t_d)/a_t=(1,2)$, $(1,3)$, $(2,3)$ and $(2,4)$. At fixed $t_0$ the two values of $t_d$ share the same energy fits and window sets, while the GEVP is solved separately for each pair.

For each jackknife sample and each energy-window combination, we first compute $\mathcal Z_i^{(n)}$, then square it and normalize over the eight states, and finally average over window combinations and reference times. The weight of a window combination is the product of the conditional weights of the individual states at the given $t_0$. 

For each coupling $|Z_i^{(n)}|^2$ the combined uncertainty consists of the following components (the indices $i,n$ are suppressed):
\begin{equation}
\begin{aligned}
\sigma^2={}&\sigma_{\mathrm{stat}}^2+\sigma_{\mathrm{win}}^2
+\sigma_{t_0}^2+\sigma_{d}^2\\
&+\sigma_{\mathrm{int}}^2+\sigma_{\mathrm{pr}}^2.
\end{aligned}
\label{eq:coupling-error}
\end{equation}
The statistical uncertainty is obtained from the final averaged coupling in each jackknife sample. The window variance is computed within each reference-time pair and then averaged over the four pairs. With $d=(t_d-t_0)/a_t$, the $t_0$ variance is obtained from the two means averaged over $d$, and the $d$ variance from the two means averaged over $t_0$. The interaction variance is the mean squared residual after subtracting the overall mean and the separate $t_0$- and $d$-dependent shifts.

The prior and regularization contribution is estimated using a first-order propagation bound on the residual energy uncertainties: for each candidate combination, the residual uncertainty of each energy is multiplied by the absolute value of the corresponding partial derivative and the products are summed; the result is then averaged over window combinations and the four reference-time pairs to give $\sigma_{\mathrm{pr}}$. The residual energy uncertainties of the individual candidates are computed with the variance-difference method of \hyperref[sec:fit-average]{Sec.~S4}. The coupling figures of the main text show the statistical uncertainty $\sigma_{\mathrm{stat}}$ and the combined uncertainty $\sigma$ separately.

Table~\ref{tab:dominant-overlaps} lists the leading normalized squared overlaps for each operator, supplementing the bar plot in the main text.
In particular, among the resolved states the normalized squared coupling of the gluonic operator is concentrated mainly in $\ket{7}$.

\begin{table}[t]\centering
\caption{Leading normalized squared overlaps $P_i^{(n)}$ for each operator. The value in parentheses is the combined uncertainty of Eq.~\eqref{eq:coupling-error}. Only the dominant entries are listed; the normalization denominator includes all eight states.}
\label{tab:dominant-overlaps}\renewcommand{\arraystretch}{1.2}
\begin{ruledtabular}
\begin{tabular}{ccc} Operator & State & $P_i^{(n)}$\\\hline
$\mathcal O_\eta$ & $\ket{0}$ & $0.99489(81)$\\
$\mathcal O_{\eta^*}$ & $\ket{1}$ & $0.862(70)$\\
$\mathcal O_H$ & $\ket{6}$ & $0.9872(14)$\\
$\mathcal O_{\phi\phi}$ & $\ket{3}$ & $0.9760(71)$\\
$\mathcal O_{f_0\eta}$ & $\ket{2}$ & $0.444(41)$\\
$\mathcal O_{f_0\eta}$ & $\ket{5}$ & $0.514(33)$\\
$\mathcal O_{G_{0^+}\eta}$ & $\ket{2}$ & $0.481(23)$\\
$\mathcal O_{G_{0^+}\eta}$ & $\ket{5}$ & $0.480(24)$\\
$\mathcal O_{G_{0^-}}$ & $\ket{7}$ & $0.9840(56)$\\
$\mathcal O_{3\eta}$ & $\ket{4}$ & $0.9976(16)$\\
\end{tabular}
\end{ruledtabular}
\end{table}

\subsection{Comparison of the seven- and eight-operator bases}
To examine the dependence of the spectrum on the pseudoscalar gluonic operator, we remove
$\mathcal O_{G_{0^-}}$ from the eight-operator basis, keep the remaining seven operators, and repeat the GEVP and the energy fits.
Both analyses use the same configuration blocks and common jackknife samples,
and retain the branch labels of Table~\ref{tab:basis} for the corresponding states.
The seven branches of the seven-operator basis correspond to $\ket{0}$--$\ket{6}$.

\begin{table}[t]\centering
\caption{Corresponding energies of the seven- and eight-operator bases. Values are $a_tE_n$ with the respective combined analysis uncertainties in parentheses. State labels follow the established correspondence.}
\label{tab:basis}\renewcommand{\arraystretch}{1.25}
\begin{ruledtabular}
\begin{tabular}{ccc} State & \shortstack{Seven-operator\\basis} & \shortstack{Eight-operator\\basis}\\\hline
$\ket{0}$ & $0.11688(74)$ & $0.11672(67)$\\
$\ket{1}$ & $0.2719(23)$ & $0.2724(50)$\\
$\ket{2}$ & $0.3118(88)$ & $0.3118(88)$\\
$\ket{3}$ & $0.3476(20)$ & $0.3504(19)$\\
$\ket{4}$ & $0.3515(66)$ & $0.3514(66)$\\
$\ket{5}$ & $0.3765(79)$ & $0.3768(80)$\\
$\ket{6}$ & $0.3889(97)$ & $0.385(11)$\\
$\ket{7}$ & --- & $0.389(20)$\\
\end{tabular}
\end{ruledtabular}
\end{table}

\end{document}